\documentclass[aps,prb,twocolumn,longbibliography,nofootinbib,superscriptaddress,floatfix]{revtex4-2}
\usepackage[T1]{fontenc}
\usepackage[utf8]{inputenc}
\usepackage{amsmath,amssymb,amsfonts}
\usepackage{times}
\usepackage{bm,bbm}
\usepackage{graphicx}
\usepackage{xcolor}
\usepackage{tikz}
\usepackage{enumitem}
\usepackage[colorlinks,linkcolor={red!50!black},citecolor={blue!50!black},urlcolor={blue!80!black}]{hyperref}
\graphicspath{{figures/}}
\newcommand{\nb}[1]{#1}

\newcommand{\tr}{\textup{Tr}}

\newcommand{\<}{\left<}
\renewcommand{\>}{\right>}

\newcommand{\zb}{\overline{z}}

\newcommand{\ub}{\overline{u}}

\newcommand{\Phihat}{\hat{\Phi}}
\newcommand{\Phidag}{\Phi^{\ddagger}}
\newcommand{\cD}{{\cal D}}
\newcommand{\cG}{{\cal G}}

\newcommand{\cR}{{\cal R}}

\newcommand{\cK}{{\cal K}}
\newcommand{\cL}{{\cal L}}

\newcommand{\ket}[1]{\left| #1 \>}
\newcommand{\bra}[1]{\< #1 \right|}

\newcommand{\vtx}[4][0.9em]{%
\begin{tikzpicture}[baseline=-0.3ex,x={(#1,0)},y={(-0.5*#1,-0.4*#1)},z={(0,#1)},
                    line width=0.35pt,line join=round]
\draw[gray!60] (0,0,0)--(1,0,0) (0,0,0)--(0,1,0) (0,0,0)--(0,0,1);
\draw (1,0,0)--(1,1,0)--(0,1,0) (1,0,0)--(1,0,1)--(0,0,1)--(0,1,1)--(0,1,0)
      (1,1,0)--(1,1,1)--(1,0,1) (1,1,1)--(0,1,1);
\fill (#2,#3,#4) circle[radius=0.16*#1];
\end{tikzpicture}}

\def\oper{{\mathchoice{\rm 1\mskip-4mu l}{\rm 1\mskip-4mu l}
{\rm 1\mskip-4.5mu l}{\rm 1\mskip-5mu l}}}

\newsavebox{\widebottombox}
\newlength{\widebottomheight}
\newenvironment{widebottomfigure}
{\begin{figure}[b]\begin{lrbox}{\widebottombox}\begin{minipage}[b]{\textwidth}}
{\end{minipage}\end{lrbox}%
\setlength{\widebottomheight}{\ht\widebottombox}\addtolength{\widebottomheight}{\dp\widebottombox}%
\global\widebottomheight=\widebottomheight
\noindent\hbox to\columnwidth{\raisebox{\dp\widebottombox}{\usebox{\widebottombox}}\hss}\end{figure}}
\newcommand{\widebottomspace}{\begin{figure}[b]\noindent\rule{0pt}{\widebottomheight}\end{figure}}

\begin{document}

\title{The many faces of random Markov generators}

\author{Wojciech Tarnowski}
\affiliation{Institute of Physics, Jagiellonian University, ul. {\L}ojasiewicza 11, 30--348 Krak\'ow, Poland}

\author{Dariusz Chru{\'s}ci{\'n}ski}
\affiliation{Institute of Physics, Nicolaus Copernicus University, Grudzi\k{a}dzka 5/7, 87--100 Toru{\'n}, Poland}

\author{Sergey Denisov}
\affiliation{Department of Computer Science, Oslo Metropolitan University, N-0130 Oslo, Norway}

\author{Karol {\.Z}yczkowski}
\affiliation{Institute of Physics, Jagiellonian University, ul. {\L}ojasiewicza 11, 30--348 Krak\'ow, Poland}
\affiliation{Center for Theoretical Physics, Polish Academy of Sciences, Al. Lotnik\'{o}w 32/46, 02-668 Warszawa, Poland}

\begin{abstract}
The {\sl cube of physics} by Bronstein and Zelmanov, spanned by the values of three fundamental constants -- the inverse speed of light $1/c$,
 the gravitational constant  $G$ and Planck’s constant  $\hbar$ --
provides a unified framework for interpolating between different physical theories. Inspired by this
 construction, we organize ensembles of random Markov generators, which govern the continuous-time dynamics 
in the space of quantum states.
We introduce different ensembles, each corresponding to  a point in a unit cube. The three axes of the  $M$-{\sl cube}, 
$(r,b,q)$, correspond to the rank $r$ (the relative number of jump operators), the degree of violation of the detailed balance condition $b$, and
the quantumness parameter $q$,
which  controls the transition from quantum to classical time-continuous Markov evolution.
We present algorithms to sample Markov generators from ensembles associated with a given point of the cube and propose random-matrix models that, in specific cases, allow for an analytical description of the spectra of these ensembles. 
We first analyze the classical and the quantum faces of the cube separately and discuss its eight vertices, populated by maximally generic Markov generators allowed by the parameter values. Then we analyze the transition between the quantum and classical faces induced by (super)decoherence and show that the rank can be preserved along this transition by imposing a specific sparsity on the jump operators. We show that similar cubes can also be introduced to classify ensembles of quantum operations and  quantum states and discuss further generalizations of the cube framework.
\end{abstract}

\maketitle

\section{Introduction}

\begin{figure}[t]
\centering
\includegraphics[width=0.9\columnwidth]{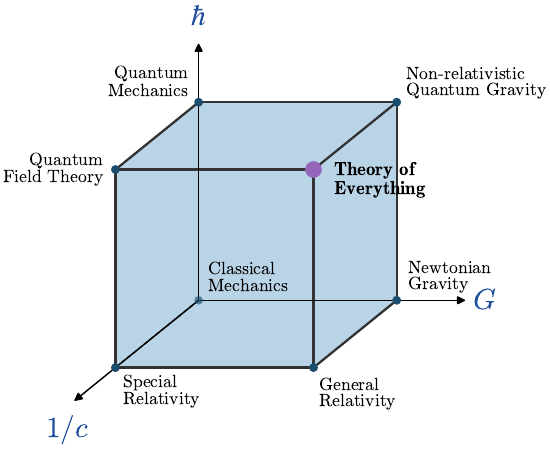}
\caption{\textbf{Bronstein cube of physical theories.} The cube of physics by Bronstein and Zelmanov allows one to interpolate between various physical theories by tuning the relative values of three fundamental constants, $
(1/c,\; G,\; \hbar)$.
 }
 \label{fig:bronstein_cube} 
\end{figure}

In 1933,
Matvei Bronstein published a  paper
representing various physical theories
as the parts of a unified geometrical structure~\cite{Br33,Br36}.
A physical theory can be labeled
by  values of three fundamental constants, the 
inverse speed of light $1/c$, the gravitational constant
 $G$, and Planck's constant $\hbar$.
Bronstein's  two-dimensional graphical scheme was  lifted  
into a full $3$-d cube  by Zelmanov~\cite{Zel67} in 1967 
and later popularized by Okun~\cite{Ok91} and Stachel~\cite{St03}.
The  Bronstein--Zelmanov 
cube of physics, shown in Fig.~\ref{fig:bronstein_cube}, 
is thus spanned by three axes
representing
relative values of $(1/c, G, \hbar)$, with
each variable 
scaled to change in the interval $[0,1]$.

Under this convention, the corner $(0,0,0)$ represents classical Galilean mechanics, $(1,0,0)$ special relativity, $(0,1,0)$ classical gravity, and $(0,0,1)$ represents non-relativistic quantum theory. The corner $(1,1,0)$ corresponds to general relativity, $(1,0,1)$ to quantum field theory, while the corner $(1,1,1)$, most distant from the origin, denotes the sought-after relativistic quantum gravity, which should provide us with a more precise description of Nature~\cite{Or18}. Any path inside the cube represents an interpolation between two physical theories~\cite{Sh25}.

The present contribution has more modest aims. Instead of analyzing transitions between fundamental physical theories, we focus on ensembles of 
Lindblad operators~\cite{GKS76,Li76}, which generate non-unitary continuous-time dynamics in the set $\Omega_N$ of density matrices of fixed dimension $N \geq 2$.
Note that the set $\Omega_N$ 
forms a convex body of real dimension $N^2-1$,
which in the case of a single qubit, $N=2$,
is equivalent to the Bloch ball embedded in ${\mathbbm R}^3$.
Further on, we will also consider quantum operations $\Psi$, which map the set $\Omega_N$ into itself and describe discrete (in time) quantum dynamics~\cite{NC10,BZ17}.

To investigate the properties of typical quantum objects, one studies ensembles of quantum states~\cite{SZ04,ZPNC11}, quantum operations~\cite{BCSZ09,CN10,SRCT20,KNPPZ21}, and Lindblad operators~\cite{Lemon19,COOG19,random1a,Luitz2020,Can,Lemon21}.
Usually one operates with the Hilbert--Schmidt measure,
which uniformly covers the entire set %
analyzed 
and implies the effect of concentration of measure \cite{AS17}:
Randomly generated quantum objects display only
 typical features most frequently. As the dimensions
of the considered sets  grow polynomially with 
the dimension $N$ of the system,
the probability to sample an \textit{a}typical object
becomes exponentially small.

Therefore, to sample random
Lindblad operators with certain desired 
properties, one needs to construct some dedicated ensembles. 
The goal of this paper is to provide recipes to construct such ensembles
of random Lindblad operators
and to analyze  their spectral properties using the tools of random-matrix theory (RMT)~\cite{AkemannBaikDiFrancesco2011}.

\begin{figure}[t]
\centering
\includegraphics[width=\columnwidth]{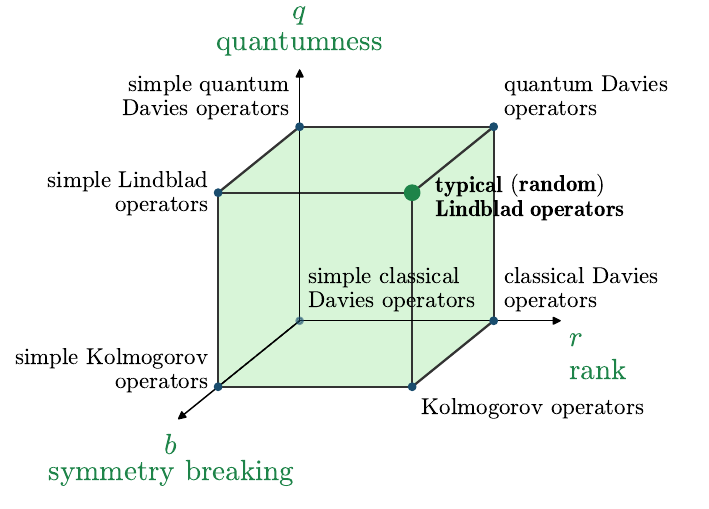}
\caption{\textbf{The $M$-cube of Markov generators.} It allows one to connect generators of classical (Kolmogorov operators) and quantum (Lindblad operators) evolutions of different ranks ($r$) and different degrees of violation of detailed balance ($b$), and to interpolate between quantum and classical generators by tuning the quantumness parameter $q$. The Davies operators are the generators that satisfy detailed balance, $b=0$~\cite{Davies1}, and `simple' refers to the operators of low rank, $r\to 0$.}
\label{fig:M_cube}
\end{figure}

In this work, inspired  by the original cube of physics~\cite{Br33,Zel67}, we propose 
 a cube of random Markov generators.
The $M$-{\sl cube}, shown in Fig.~\ref{fig:M_cube}, is spanned by three parameters,
$(r,b,q)$, each belonging to the unit interval.
The first parameter $r$ represents
the (relative) rank of the Kossakowski matrix $K$,
which sets the  number $R_{\cL} = \lfloor r (N^2-1) \rfloor + 1 $ of jump operators $L_j$, $j=1,...,R_{\cL}$, governing the open evolution.
The second parameter $b$ corresponds to
{\sl breaking} of the detailed balance
\cite{Alicki-DB,Gorini-DB2}. The exact detailed balance, $b=0$, implies
that the operator $\cal L$ becomes Hermitian 
and its spectrum is real.
Varying the last {\sl quantumness} parameter $q$
 from $1$ to $0$, we can control the degree of the decoherence and describe the transition from quantum to classical time-continuous Markov evolution~\cite{Lemon21}. 
 This axis corresponds
 to the axis labeled with $\hbar$ of the Bronstein cube. Thus, each point $(r,b,q)$ of the cube determines an ensemble of Markov generators.

We design algorithms
to sample random Markov generators for a given triple $(r,b,q)$, define the
corresponding ensembles of random matrices,
and compare the spectra of both the generators and the random matrices.
In particular, we address the limit $q \to 0$ and analyze ensembles of %
Kolmogorov operators $\cal K$, obtained by applying superdecoherence to the Lindbladians living on the face $q=1$~\cite{Lemon21}.
The classical face of the cube, obtained by setting $q=0$,
has to be treated with special care, as the ranks 
of matrices $\cal L$  of size $N^2$ and $\cal K$ of order $N$ cannot be compared directly. We propose a solution to this problem.

The paper is organized as follows.
In Section~\ref{sec:RandomLindblad} we provide necessary definitions and recall key properties of Lindblad operators and the dynamics induced by them.
Section~\ref{Sec:3} presents the cube of Lindblad operators and defines its three axes on both faces of the cube.
The two faces are first analyzed independently, each populated by Markov generators that are as generic as the values of the parameters allow.
In Section~\ref{sec:classical} we analyze the classical face, $q=0$, where ensembles of Kolmogorov operators are located, and discuss its four vertices.
The opposite, quantum face, $q=1$, and its four vertices are analyzed in Section~\ref{Sec:face}.
The transition between the two faces through superdecoherence is the subject of Section~\ref{quant_class}. There we show that the rank of a generic Lindblad operator is not preserved by decoherence, and that rank preservation requires severely restricted operators at the quantum face and, consequently, at the classical one.
Two subsequent sections, \ref{MapCube} and \ref{App:stateCube},
present cubes of random quantum
operations and random quantum states, respectively.
Possible generalizations are mentioned in Section~\ref{Generalizations}, and Section~\ref{outlook} summarizes the results and outlines several open questions. Technical details are given in the Appendices.

\section{Random Lindblad operators}
\label{sec:RandomLindblad}

Consider a quantum state $\rho=\rho^{\dagger} \ge 0$
in the Hilbert space of dimension $N$.
The physical evolution of the state in discrete time
can be described with a completely positive
quantum map $\Psi$~\cite{BZ17},
which can be presented in the Kraus form 
$\rho'=\Psi(\rho)=\sum_{i=1}^R A_i \rho A_i^{\dagger}$.
The integer number $R\le N^2$ is called the {\sl Kraus rank} of the map $\Psi$.
If Kraus operators, $\{A_j\},~j=1,...,R$, resolve the identity,
$\sum_{i=1}^R A_i^{\dagger} A_i={\oper}$,
such a map preserves the trace and is called a quantum operation~\cite{BZ17} or a quantum channel~\cite{WOLF} (or just a CPTP map~\cite{Watrous_2018quantinf}).

Markov evolution of a quantum state 
in continuous time  can be described by the celebrated
Gorini--Kossakowski--Lindblad--Sudarshan (GKLS)
differential equation~\cite{GKS76,Li76,CP17},
\begin{equation}
\label{GKLS}
\dot{\rho} = -\frac{i}{\hbar} [H,\rho] + \cL_D(\rho). 
\end{equation}
Here $H$ denotes
the Hamiltonian of the system, while $\cL_D$ is the dissipative Lindbladian, given by
\begin{equation}
\label{GKLS-Diss}
\cL_D(\rho)=
\sum_{i,j,k,l=1}^{N}
K_{ij,kl}
\left(
E_{ij}\rho E_{kl}^{\dagger}
-\frac{1}{2}
\bigl\{
E_{kl}^{\dagger}E_{ij},\rho
\bigr\}
\right),
\end{equation}
where $\bigl\{... \bigr\}$ is the anticommutator,  $\{\ket{i}\}$, $i=1,...,N$, is an orthonormal basis,  and $\{E_{ij} = \ket{i}\bra{j}\}$ is the set of matrix units. 
Although these matrices are not Hermitian, their set is convenient to use as an operator basis to describe the process of decoherence and the quantum to classical transition, 
see Sections~\ref{Sec:3} and \ref{quant_class}.

The Kossakowski matrix $K$  of order $N^2$ is Hermitian, 
$K_{ii',jj'} = \overline{K}_{jj',ii'}$, and positive semi-definite,  $K\ge 0$. 
Sometimes the jump operators are assumed traceless,
so the Kossakowski matrix $K$ can be represented in a 
basis of $N^2-1$ traceless operators~\cite{Lemon19, Lemon21},
but here we do not make such an assumption
and represent $K$ by a matrix of size $N^2$.

Restricting the evolution to the diagonal of the density matrix, $p_i=\bra{i}\rho\ket{i}$, one recovers classical dynamics 
\begin{equation}
    \dot{p}_i = \sum_{j}\cK_{ij} p_j, \label{eq:PauliClassical}
\end{equation}
where the Kolmogorov operator %
$\cK_{ij} = K_{ij,ij} - \delta_{ij}\sum_k K_{kj,kj}$ is determined by the diagonal elements of the Kossakowski matrix. A continuous and smooth transition from quantum to classical Markov generators can be realized by gradually suppressing the off-diagonal elements of the Kossakowski matrix in a process called \textit{superdecoherence}~\cite{KCPZ18, Lemon21}.

The classical notion of detailed balance can be extended to the GKLS
dynamics~\cite{Alicki-DB,Gorini-DB2,Gorini78}. If the steady state density matrix is decomposed as $\rho_{ss} = \sum_{i} p^{ss}_i\ket{i}\bra{i}$, detailed balance with respect to $\rho_{ss}$ imposes the relation between elements of the Kossakowski matrix, 
\begin{equation}
    K_{ij,kl}\; p_l^{ss} = K_{lk,ji}\; p_k^{ss}. \label{eq:KossakowskiDB}
\end{equation}

In contrast to the classical case, quantum detailed balance is much more restrictive. Not only does it impose certain relations between elements of $K$, but it also forces some of them to be zero, depending on the degeneracy in the spectrum of $\rho_{ss}$. In the typical case of no degeneracies, the resulting Lindblad operator is almost identical to the one describing classical dynamics. Therefore, in this work we choose the stationary state to
be maximally mixed, $\rho_{ss}=\oper/N$,
since the quantum part of the corresponding Lindbladian is least constrained (we discuss the general case of arbitrary $\rho_{ss}$ in Section~\ref{Generalizations}). 
It is noteworthy that,  for large $N$,
the steady state of a random Lindblad operator is typically
close to the maximally mixed state~\cite{DetailedBalance2023}.

We further remark that, for the maximally mixed steady state,
the detailed balance condition, Eq.~\eqref{eq:KossakowskiDB}, can also be written as $K^T=K^F$,
where $^T$ denotes the transposition while $^F$
the flip (swap) operation,  $K_{ij,kl}^F= K_{ji,lk}$.
Note that while both  transformations are  basis dependent, 
the detailed balance condition is basis independent.
If one chooses to represent $K$ in a Hermitian basis, 
then $K=K^F$, so  the detailed balance condition reads $K=K^T$,
and thus the Kossakowski matrix becomes real and symmetric
\cite{DetailedBalance2023}. %

Being positive semidefinite, the Kossakowski matrix  admits representation $K=YY^{\dagger}$.
Defining 
\begin{equation}
    L_{\alpha} = \sum_{i,j=1}^{N} Y_{ij,\alpha} E_{ij}, \label{eq:jumpKraus}
\end{equation}
we obtain the representation of the dissipative Lindblad operator in terms of jump operators $L_{\alpha}$,
\begin{equation}
    \cL_{D}(\rho) = \sum_{\alpha=1}^{R_{\cL}} L_{\alpha}\rho L_{\alpha}^{\dagger} - \frac{1}{2} \{ L_{\alpha}^{\dagger}L_{\alpha},\rho \}.
    \label{eq:Lindblad_jump}
\end{equation}
The number $R_{\cL}$ of the jump operators is defined by the  rank of the Kossakowski matrix and henceforth we refer to it as {\sl Kossakowski rank} of the Lindblad operator.  The jump representation is particularly useful here,  since the detailed balance condition with respect to the maximally  mixed state
means that one can find a representation of a Lindbladian with Hermitian jump operators.

Note that the Hamiltonian part of the Lindblad operator $\cal L$ does not survive superdecoherence~\cite{Lemon21} and thus does not affect the resulting Kolmogorov operator $\cal K$. Therefore, we will address only the case $H=0$ here (see, however, Section~\ref{Generalizations} for a brief discussion of the case $H \neq 0$).
Furthermore, if all jump operators $L_{\alpha}$ are diagonal, the corresponding Lindbladian dynamics 
describes decoherence of the density matrix, which does not affect probabilities. 
Therefore, no part of such a Lindbladian survives superdecoherence 
 and the resulting Kolmogorov operator is equal to zero.

\section{$M$-cube: The cube  of random Markov generators}
\label{Sec:3}

In this section we introduce a family of random Lindblad operators labeled with tunable relative rank $r$, degree $b$ of detailed-balance violation (which we also refer to as ``symmetry breaking''), and degree of quantumness $q$. All three take values in the unit interval and thus form a unit cube, the $M$-cube.

\subsection{Three axes of the $M$-cube}

First we consider the degree $b$ of violation of detailed balance. To begin with, we assume that we are dealing with the fully quantum case with no restrictions on the rank, i.e., the full-rank case, $R_{\cL}=N^2$.

We start with the observation that introducing randomness at the level of the Kossakowski matrix is impractical, since it must be simultaneously positive semidefinite and satisfy the twisted symmetry associated with detailed balance. Instead, we use jump operators, on which the detailed balance is easier to impose, and from which we construct the Kossakowski matrix by using Eq.~\eqref{eq:jumpKraus}. %

The limit $b=1$ corresponds to the case in which no constraints related to detailed balance are imposed. Here the most natural, that is the most \textit{random}, choice of $\{L_{\alpha}\}$,  $\alpha=1,\ldots,R_{\cL}$, is to sample them from the Ginibre ensemble $\mathrm{GinUE}_N$~\cite{Gi65} (that was the choice in Ref.~\cite{Can}). The ensemble is normalized such that, in the asymptotic limit, the spectra are confined to the unit disk~\cite{Gi84}. In the opposite limit of the perfect detailed balance, $b=0$, all jump operators can be chosen  Hermitian~\cite{Davies1,Alicki-DB,DetailedBalance2023}. Here,  the most natural choice is to sample $\{L_{\alpha}\}$ from the $\mathrm{GUE}_N$ ensemble. For any $b \in [0,1]$, interpolating between these two limits, jump operators $L_{\alpha}$ are sampled from a Gaussian elliptic ensemble,
$\mathrm{eGinUE}_N(\tau)$~\cite{Fyodorov1997,Akemann2023}, i.e.,  $L_{\alpha} = \big(\sqrt{1+\tau}\,H^{\mathrm{GUE}}_1 + i\sqrt{1-\tau}\,H^{\mathrm{GUE}}_2\big)/\sqrt{2}$, $\tau=1-b \in[0,1]$, where $H^{\mathrm{GUE}}_{1,2}$ are members of the $\mathrm{GUE}_N$ ensemble. 

Next we consider the relative rank $r$  for the quantum regime, $q > 0$. Since the Kossakowski matrix is represented in the full basis $\{E_{ij}\}$ of $N^2$ matrix units, its rank is bounded as $1\leq R_{\cL} \leq N^2$, and we define $r= (R_{\cL}-1)/(N^2-1)$, so that $r \in [0,1]$.

The quantumness parameter $q$ is defined in an operational way. Namely, first we sample a set of $R_{\cL}=r(N^2-1)+1$ jump operators $L_{\alpha}$ from $\mathrm{eGinUE}_N(\tau)$ and then decoherify the corresponding Lindblad operator by suppressing the off-diagonal elements of its Kossakowski matrix, 
\begin{equation}
\tilde K(q) = q\,K + (1-q)\,K_{\rm diag},
\label{decoher}
\end{equation}
where $K_{\rm diag}$ is the diagonal part of $K$ in the basis of matrix units $\{E_{ij}\}$, so that the entries $\tilde K_{ij,kl}(q)=q\,K_{ij,kl}$ with $(i,j)\neq (k,l)$ are suppressed, while the diagonal entries are kept.
In the limit $q=0$, the diagonal subspace closes, and the diagonal elements of the density matrix, $p_j=\rho_{jj}$, evolve as
\begin{equation}
\dot p_i=\sum_j \cK_{ij}p_j,
\label{eq:PauliClassical2}
\end{equation}
where the elements of the Kolmogorov operator $\cK$ are 
\begin{equation}
\cK_{ij}:=K_{ij,ij}-\delta_{ij}\sum_k K_{kj,kj}.
\end{equation}

In the limit $q=0$ the off-diagonal elements of the density matrix evolve independently. Indeed, for a diagonal Kossakowski matrix with entries $S_{ij}=K_{ij,ij}$ one finds
$\cL^{cl}(E_{kl}) = d_{kl}E_{kl}$ for $k\neq l$, with
\begin{equation}
\begin{aligned}
d_{kl}=d_{lk}&=-\frac{1}{2}\sum_{i=1}^{N}\left(S_{ik}+S_{il}\right)\\
&=\frac{1}{2}\left(\cK_{kk}+\cK_{ll}\right)-\frac{1}{2}\left(S_{kk}+S_{ll}\right),
\end{aligned}
\label{eq:dkl}
\end{equation}
while the diagonal elements evolve according to \eqref{eq:PauliClassical2}.
Note that $d_{kl}$ cannot be written as a sum over full columns of $\cK$, as these sums vanish; the pure-dephasing rates $S_{kk}$, which do not enter $\cK$, contribute only to the decay of coherences. Therefore, the full Lindbladian can be decomposed as $\cL^{cl} = \cK \oplus \cD \oplus \cD$, where $\cD$ is a diagonal matrix of size $N(N-1)/2$, whose elements are $d_{kl}$, $k<l$.

\smallskip

\textit{Axes on the classical face.} The parameters $r$ and $b$ can also be defined intrinsically on the classical face, without reference to a quantum generator from which $\cK$ descends.
A Kolmogorov operator is fixed by the off-diagonal rates $S_{ij}\ge 0$, $i\neq j$ (rate of the jump $j\to i$), through $\cK_{ij}=S_{ij}-\delta_{ij}\sum_k S_{kj}$.
It is generated by the classical Lindbladian with jump operators $\sqrt{S_{ij}}\,E_{ij}$, whose Kossakowski matrix is diagonal, and whose rank is equal to the number $R_{\cK}$ of non-zero off-diagonal elements of $\cK$. We call $R_{\cK}$ the \textit{(classical) rank} of Kolmogorov operator $\cK$. It is bounded, $1\le R_{\cK}\le N(N-1)$, and we set $r=(R_{\cK}-1)/(N(N-1)-1)$. The mean number of non-zero off-diagonal entries in a column of $\cK$ is $R_{\cK}/N\approx rN$.
Note that $R_{\cK}$ is neither the matrix rank of $\cK$ (which does not exceed $N-1$, since the columns of $\cK$ sum to zero), nor the minimal Kossakowski rank of a Lindbladian whose diagonal dynamics is given by $\cK$ (for instance, a single unitary jump operator equal to a permutation matrix $P$ produces $\cK=P-\oper$ with $N$ non-zero rates, but has Kossakowski rank $R_{\cL}=1$; see Section~\ref{quant_class}).

Detailed balance with respect to the uniform distribution, $p^{ss}_i=1/N$, the classical counterpart of $\rho_{ss}=\oper/N$, reads $S_{ij}=S_{ji}$, so that $\cK=\cK^{T}$ and its spectrum is real. This is also what Eq.~\eqref{eq:KossakowskiDB} implies for the diagonal entries $K_{ij,ij}$ when $\rho_{ss}=\oper/N$.
As a maximally generic classical ensemble we take
\begin{equation}
S_{ij}=M^{cl}_{ij}\,|X_{ij}|^2,\;\; X\in \mathrm{eGinUE}_N(\tau),\;\; \tau=1-b,
\label{eq:classical_generic}
\end{equation}
where $M^{cl}$ is a random $0/1$ off-diagonal pattern with $R_{\cK}$ non-zero entries, chosen symmetric, $M^{cl}=(M^{cl})^T$, whenever $b<1$, and the rates are rescaled so that $\sum_{i\neq j}S_{ij}=N$. The rates are then exponentially distributed, independent up to the pair correlation
$\mathrm{corr}(S_{ij},S_{ji})=\tau^2=(1-b)^2$, which follows from $\langle X_{ij}X_{ji}\rangle=\tau\langle|X_{ij}|^2\rangle$ and $\langle X_{ij}\overline{X}_{ji}\rangle=0$. Hence $b=0$ gives symmetric rates (detailed balance) and $b=1$ independent ones. As shown in Section~\ref{quant_class}, Eq.~\eqref{eq:classical_generic} is, up to the normalization, exactly the superdecoherence image of a single generic jump operator. Replacing $|X_{ij}|^2$ by $\sum_{\alpha=1}^{m}|X^{\alpha}_{ij}|^2$ produces Gamma-distributed rates, which become self-averaging for large $m$, as happens for the rates obtained by decoherence of Lindbladians of high rank.

\begin{figure*}[t]
\centering
\includegraphics[width=0.85\textwidth]{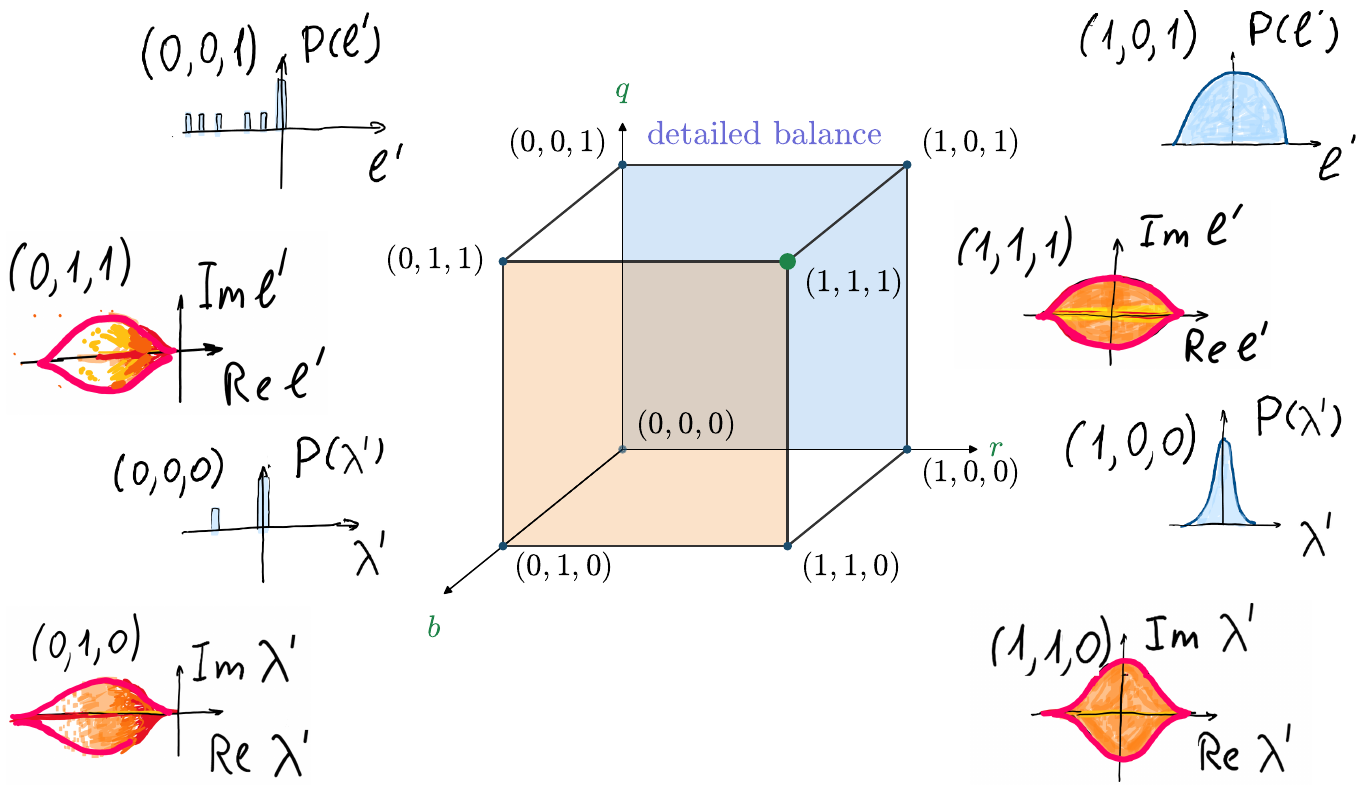}
\caption{\textbf{Spectra of the Markov generators  at the eight vertices of the $M$-cube.} The vertices have coordinates $(r,b,q)$. The upper, quantum face, $q=1$, hosts Lindblad operators with eigenvalues $\ell$, and the lower, classical face, $q=0$, represents Kolmogorov operators with eigenvalues $\lambda$. At the full-rank vertices, $r=1$, the sketches show the rescaled eigenvalues $\ell'=N(\ell+1)$, see Eq.~\eqref{eq:borderline11}, and $\lambda'=(\lambda+N\mu)/\sqrt{Nv}$, where $\mu$ and $v$ are the mean and the variance of the rates, see Eqs.~\eqref{eq:Kolmogorov_dense} and~\eqref{eq:borderline1}. At the vertex $(0,0,1)$ the rescaling is $\ell'=N^2\ell$, see Fig.~\ref{fig:vertex001}. At the vertex $(0,1,0)$ the sketch shows the approach to the vertex, with several rates per column. The spectra at the other vertices with $r=0$ are given in Sections~\ref{sec:classical} and~\ref{Sec:face}. On the face $b=0$ detailed balance holds and the spectra are real, so the sketches show the densities $P(\ell')$ and $P(\lambda')$. For $b=1$ the sketches show the shape of the spectral support and corresponding spectral densities in the complex plane. The pink contours represent the boundaries of the spectral supports obtained using  random-matrix models.}
\label{fig:generator_cube}
\end{figure*}

\begin{figure*}[t]
\centering
\includegraphics[width=0.75\textwidth]{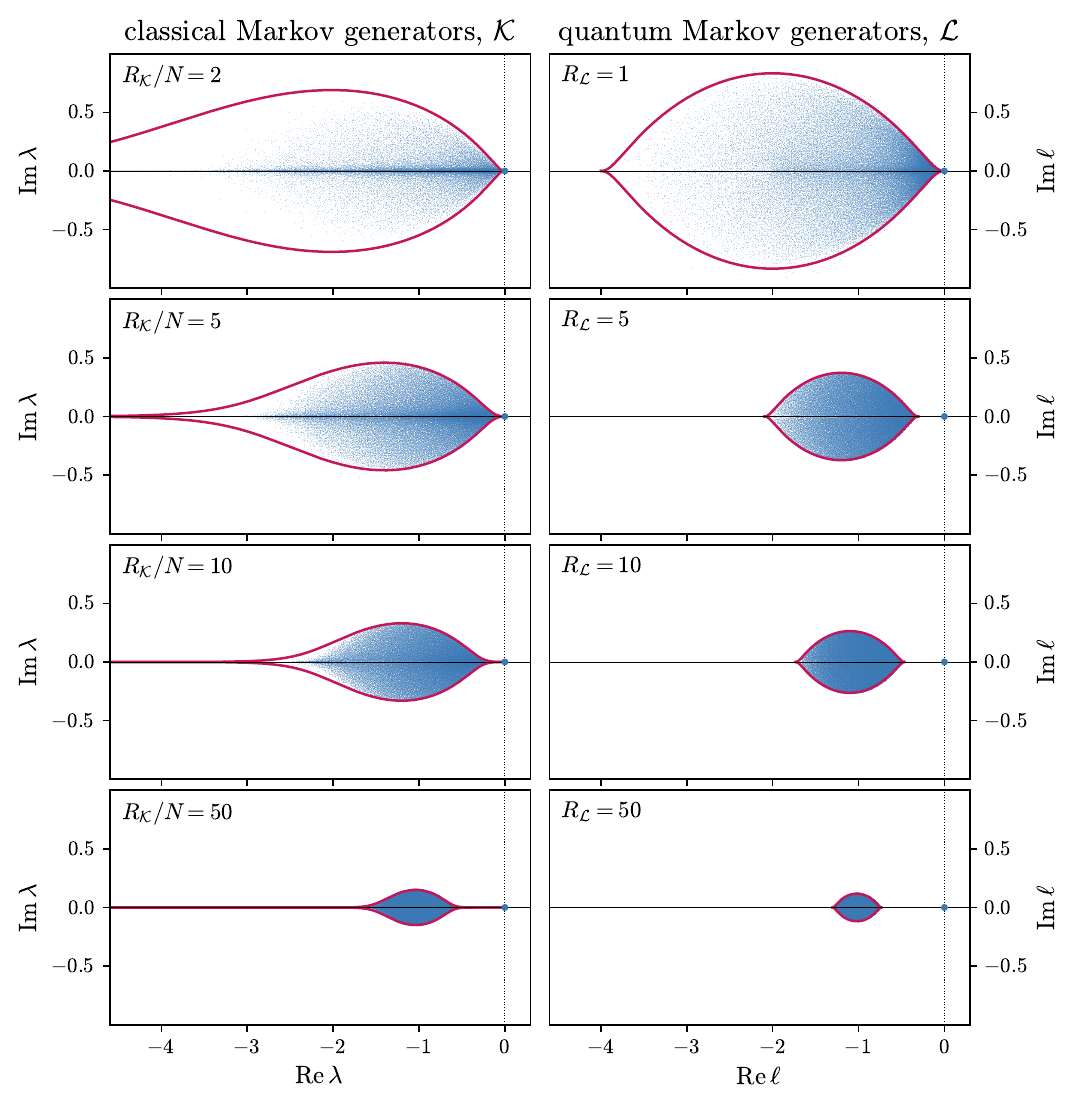}
\caption{\textbf{Spectra of random Markov generators near the edge $\{r=0,b=1,q\}$.} The absolute rank  increases from top to bottom: $R_{\cK}/N=2$, $5$, $10$, $50$ (left) and $R_{\cL}=1$, $5$, $10$, $50$ (right). Left column: Kolmogorov operators, $q=0$, of the ensemble~\eqref{eq:classical_generic} with $R_{\cK}/N$ non-zero rates per column on average, $N=10^4$, $10$ samples per panel. The pink lines show the contour~\eqref{eq:contour_lowrank}. Right column: Lindblad operators, $q=1$, with $R_{\cL}$ Ginibre jump operators, $N=100$, $10$ samples per panel. The pink lines show the contour $\mathrm{Lemon}_{R_{\cL}}$, Eq.~\eqref{eq:lemon_m}.}
\label{fig:lowrank}
\end{figure*}

\subsection{Eight vertices of the $M$-cube: Generic versus rank-preserving ensembles}
\label{sec:cases}

The vertices of the cube represent some special cases of the models already discussed in the literature, but also indicate the existence of novel ensembles that have not been studied so far. The spectral properties of the latter  are discussed in Sections~\ref{sec:classical}, \ref{Sec:face} and \ref{quant_class}.

A sketch summary of the spectral densities of the `vertex' operators is presented in Fig.~\ref{fig:generator_cube}. %
We  distinguish between two different cases, \textbf{case (i)}, when no constraints are imposed on the Lindblad operators apart from the values of the three parameters, and \textbf{case (ii)}, when we address ensembles consisting of Lindblad operators that are \textit{guaranteed} to preserve the rank $r$ and the symmetry-breaking parameter $b$ under the action of superdecoherence, Eq.~\eqref{decoher}.

In Sections~\ref{sec:classical} and \ref{Sec:face} we analyze the two faces separately and populate the eight vertices following case (i),  first the four classical vertices, then the four quantum ones.
Case (ii) is discussed in Section~\ref{quant_class}. There we show that superdecoherence  does not preserve the rank in general, and that the rank preservation requires very restricted operators on the quantum face and, as a result, leads to very restricted operators on the classical face.

\section{Classical face of the $M$-cube,  $(r,b,0)$}
\label{sec:classical}

The classical face is populated by Kolmogorov operators $\cK$, Eq.~\eqref{eq:PauliClassical}.  We use the generic ensemble~\eqref{eq:classical_generic}, normalized as $\sum_{i\neq j}\cK_{ij}=N$, so that the mean diagonal element of $\cK$ equals $-1$, as for Lindbladians normalized by ${\rm Tr}K=N$.
Every Kolmogorov operator has the eigenvalue $0$, with the left eigenvector $(1,\dots,1)$, and by the Gershgorin theorem~\cite{AkemannBaikDiFrancesco2011} all its eigenvalues lie in the discs centered at $\cK_{jj}\le 0$ with radii $|\cK_{jj}|$, hence ${\rm Re}\,\lambda\le 0$. At $b=0$ the generator is symmetric and its spectrum is real.

Below we briefly describe the ensembles of Kolmogorov operators occupying the four vertices of the classical face.

\begin{itemize}[leftmargin=4ex,labelwidth=3ex,labelsep=1ex,align=left]

\item[\vtx{1}{1}{0}] \textit{Vertex $(1,1,0)$}.  This is the place for unconstrained random Kolmogorov operators $\cK$ of full classical rank, $R_{\cK}=N(N-1)$ (recall that this is the total number of non-zero off-diagonal elements of $\cK$). The spectral bulk is confined to a spindle-shaped support~\cite{Timm1,Lemon21}. The spindle contour was also detected in the spectra of Markov flows on random graphs~\cite{Chafai2014}, where it was stated that
it can be obtained as the free convolution of a disk and a Gaussian distribution.
For the generic ensemble~\eqref{eq:classical_generic}, the rates are independent exponential variables with mean $1/(N-1)$ and variance $1/(N-1)^2$, so the spindle is centered at $-1$ and has width of order $N^{-1/2}$; see Eq.~\eqref{eq:Kolmogorov_dense} below.

\item[\vtx{0}{1}{0}] \textit{Vertex $(0,1,0)$}. Since $b=1$, no symmetry  is required here. At the strict vertex, $r=0$, the rank is $R_{\cK}=1$, and the Kolmogorov operator has a single rate in the whole matrix, $S_{ab}=N$ for some $a\neq b$. Thus $\cK=N(E_{ab}-E_{bb})$ and the spectrum is $\{0^{(N-1)},-N\}$.

Non-trivial ensembles emerge when the vertex is approached in the limit $N\to\infty$ with a fixed number $m$ of random rates per column~\cite{Nakerst2023}. Then $R_{\cK}=mN$, so $r\simeq m/N\to 0$ and the ensemble tends to the vertex, although $R_{\cK}$ itself grows. Consider first exactly one rate per column, $m=1$, $R_{\cK}=N$, so that $r=(N-1)/(N(N-1)-1)\approx 1/N$, with the target state chosen at random. The corresponding graph is a random mapping $j\mapsto f(j)$, and
\begin{equation}
\cK=(P-\oper_N)\,V,~ P_{ij}=\delta_{i,f(j)},~ V={\rm diag}(v_j),
\end{equation}
where $v_j=S_{f(j)j}$. Each connected component of such a graph contains a single directed cycle with trees attached to it. Ordering the states according to their distance from the cycles brings $\cK$ to a block-triangular form. Every tree state contributes a real eigenvalue $-v_j$, while a cycle of length $c$ with rates $v_1,\dots,v_c$ contributes the $c$ roots of $\prod_{k=1}^{c}(\lambda+v_k)=\prod_{k=1}^{c}v_k$. For equal rates these roots lie on the circle $\lambda=v(e^{2\pi i n/c}-1)$, $n=0,\dots,c-1$, and for random rates the circle is deformed into loops. The number of cyclic states of a random mapping is of order $\sqrt{N}$, so the fraction of complex eigenvalues vanishes as $N^{-1/2}$. The spectral density converges to the density of $-v_j$, which for exponential rates of unit mean reads $P(\lambda)=e^{\lambda}$, $\lambda\le 0$. The degeneracy of the zero eigenvalue equals the number of connected components and grows only logarithmically with $N$. A pronounced real tail is also visible in Fig.~8 of Ref.~\cite{Nakerst2023}, but its origin is different. In that ensemble each state has exactly one outgoing and one incoming rate, so $P$ is a permutation matrix and the graph consists of disjoint directed cycles without trees. The tail is then produced by the cycles themselves, as away from $\lambda=-1$ the random diagonal matrix $V$ dominates and the eigenvalues lie close to $-v_j$.

With more non-zero rates per column the picture changes qualitatively. We consider the ensemble~\eqref{eq:classical_generic}, in which the rates are placed at random, so that the number of rates in a column fluctuates around its mean, $m=R_{\cK}/N$. For $m \ge 2$, a giant strongly connected component appears and the bulk of the spectrum becomes complex. At fixed $m$ the spectrum does not depend on $N$, so near the vertex the scale is set by the  rank per column. The boundary of the bulk is
\begin{equation}
\frac{2N}{R_{\cK}}\,\mathbb{E}\!\left[\frac{1}{|\lambda-\cK_{jj}+\eta|^{2}}\right]\!=1,\;\; \eta\sim\Gamma\!\left(3,\frac{N}{R_{\cK}}\right)\!,
\label{eq:contour_lowrank}
\end{equation}
where $\cK_{jj}$ is a diagonal element of $\cK$ and $\eta$ an independent Gamma variable (see Appendix~\ref{App:lowrank}). This is the free convolution of a disk of radius $\sqrt{2N/R_{\cK}}$ with the distribution of $\cK_{jj}-\eta$. The shift by $\eta$ appears because each diagonal element $\cK_{jj}$ enters weighted by the squared rates $S_{ij}^2$ of its column. %
Since $\cK_{jj}-\eta\le 0$, the contour closes with a cusp exactly at $\lambda=0$ and so the spectral gap closes.  For $1\ll R_{\cK}/N\ll N$ the distribution of $\cK_{jj}-\eta$ becomes Gaussian, and Eq.~\eqref{eq:contour_lowrank} turns into a spindle of the same shape as at the vertex $(1,1,0)$, Eq.~\eqref{eq:Kolmogorov_dense}, centered at $-1$ with the width $\sqrt{2N/R_{\cK}}$. When $R_{\cK}/N$ becomes comparable with $N$, the width is $\sqrt{2N/R_{\cK}-1/N}$, which at full rank reduces to $N^{-1/2}$, in agreement with Eq.~\eqref{eq:Kolmogorov_dense}. The convergence to the spindle with the increase of $R_{\cK}/N$ is continuous; see the left column of Fig.~\ref{fig:lowrank}.

\item[\vtx{1}{0}{0}] \textit{Vertex $(1,0,0)$}. This is the place for Kolmogorov operators of full rank, $R_{\cK}=N(N-1)$,
satisfying the  detailed balance condition~\cite{vanKampen2007}.  The  spectrum of $\cK$ is therefore real. Since it is the full-rank case, all off-diagonal rates are non-zero in both cases (i) and (ii), which differ only in the distribution of the rates, exponential in the case (i) and self-averaging in the case (ii). The corresponding ensemble was analyzed in Ref.~\cite{DetailedBalance2023}, where the spectral density was evaluated analytically. It was also shown that the real marginal of the spindle gives a very good approximation of the density.

\item[\vtx{0}{0}{0}]  \textit{Vertex $(0,0,0)$}. At $b=0$ the support of the rates is symmetric, so $R_{\cK}$ is even and the exact vertex $R_{\cK}=1$ cannot be reached. The closest point, $R_{\cK}=2$ and $r_{\rm min}=1/(N(N-1)-1)$, is populated by Kolmogorov operators with a single symmetric pair of rates in the whole matrix,
$S_{ab}=S_{ba}=N/2$. Thus $\cK=\frac{N}{2}\left(\begin{smallmatrix}-1&1\\1&-1\end{smallmatrix}\right)\oplus\mathbf{0}_{N-2}$ and the spectrum is $\{0^{(N-1)},-N\}$.

As for the vertex $(0,1,0)$, non-trivial ensembles emerge when the vertex is approached in the limit $N\to\infty$ with a fixed number $m$ of rates per column, $R_{\cK}=mN$, so that $r\simeq m/N\to 0$. For exactly one rate per column, $m=1$, the symmetric support forms a random perfect matching, and the Kolmogorov operator can be brought, via state relabeling, into a block diagonal form with $2\times 2$ blocks,

\begin{equation}
\cK = \bigoplus_{\mu}
\begin{pmatrix}
-w_{\mu} & w_{\mu}\\
w_{\mu} & -w_{\mu}
\end{pmatrix},
\end{equation}
i.e., it splits into a set of two-state cycles. For odd $N$ it is not possible to have exactly one non-zero off-diagonal element in each column and to satisfy the detailed balance condition, so at least one state has to be decoupled and the corresponding column is entirely zero. The spectrum consists of the zero eigenvalue of degeneracy $\lceil N/2\rceil$ and of the set $\{-2w_{\mu}\}$. For the ensemble~\eqref{eq:classical_generic} with even $N$, the rates $w_\mu$ are exponential with unit mean, which gives $P(\lambda)=\frac{1}{2}\delta(\lambda)+\frac{1}{4}e^{\lambda/2}$, $\lambda\le 0$.

\end{itemize}

\subsection{Full-rank edge of the classical face}

Along the edge $r=1$ of the classical face, the spectra of the corresponding operators can be described with RMT models. 

Let the rates $\cK_{ij}$, $i\neq j$, be identically distributed with mean $\mu$ and variance $v$, with correlation coefficient $\tau^2=(1-b)^2$ between $\cK_{ij}$ and $\cK_{ji}$. Writing $\cK_{ij}=\mu+\delta \cK_{ij}$, the mean part, including its contribution to the diagonal, is $\mu(J-N\oper)$, where $J$ is the all-ones matrix. The flat (van der Waerden) matrix $\mu J$ is rank one. It is responsible for the zero eigenvalue only and can be neglected in the description of the bulk, as discussed in Section~\ref{quant_class}, while the term $-N\mu\oper$ sets the center of the bulk. The fluctuations $\delta \cK$ form an elliptic matrix on the scale $\sqrt{Nv}$, while, by the central limit theorem, the diagonal elements $-\sum_{k\neq j}\cK_{kj}$ are Gaussian with mean $-(N-1)\mu$ and the same scale $\sqrt{Nv}$. Their correlations with the off-diagonal entries are negligible for large $N$. The bulk is therefore described by the model
\begin{equation}
     \cK \approx -N\mu\,\oper + \sqrt{Nv}\,\left( {C}_{\tau^2}
     - {\cal A}_{G}\right),
\label{eq:Kolmogorov_dense}
\end{equation}
where $C_{\tau^2}$ is a real elliptic matrix with element variance $1/N$ and ${\cal A}_G$ is a diagonal matrix with independent standard Gaussian entries.
For the generic ensemble~\eqref{eq:classical_generic} with exponential rates one has $\mu=1/(N-1)$ and $v=\mu^2$, so the scale is $\sqrt{Nv}\approx N^{-1/2}$ and the shift of the center from $-1$, of order $1/N$, is negligible. For rates that arise from decoherence of a full-rank Lindbladian, each rate is a sum of $N^2$ independent terms, $v\approx N^{-4}$, and the scale is $N^{-3/2}$~\cite{KNPPZ21}. Here the normalization ${\rm Tr}K=N$ includes also the $N$ dephasing rates $S_{jj}$, so $\mu=1/N$ and the bulk is centered at $-1$. In both cases the support is the same spindle, given by the free convolution of the elliptic law and the Gaussian distribution~\cite{Chafai2014,Timm1}.

The borderline of the spectrum of the rescaled Kolmogorov operator, $\cK' = (\cK + N\mu\,\oper)/\sqrt{Nv}$, is given by the solution of the equation

\begin{equation}
z = u + (1-b)^2\ub + (1-b)^2 \frac{u G_{\cK}(u) - \ub G_{\cK}(\ub)}{u-\ub},  
\label{eq:borderline1}
\end{equation}
where $u$ is an auxiliary complex number that solves
\begin{equation}
G_{\cK}(u) - G_{\cK}(\ub ) + u-\ub = 0, 
\label{eq:borderline2}
\end{equation}
with
\begin{equation}
G_{\cK}(u) = \sqrt{\frac{\pi}{2}}\, e^{-u^2/2}\left[ \textup{Erfi}\left(\frac{u}{\sqrt{2}}\right) - i\, \textup{sgn}(\textup{Im}\, u)\right].
\label{eq:GKolmog}
\end{equation}
Here $ \textup{Erfi}(u) = -i\textup{Erf}(iu)$ and $\textup{Erf}(u) = \frac{2}{\sqrt{\pi}} \int_0^u e^{-t^2}dt$ is the error function.
$G_{\cK}$ is the Green's function of the standard Gaussian distribution.

In the detailed balance case the density of real eigenvalues is encoded in the Green's function $G(z)$ that solves the Hermitian Pastur equation
\begin{equation}
     G_{\cK}(z-G(z))=G(z).
\end{equation}

The density of eigenvalues is obtained from the Sokhotski--Plemelj formula, as in Section~\ref{Sec:face}. The derivation of Eqs.~\eqref{eq:borderline1}--\eqref{eq:GKolmog} is given in Appendix~\ref{App:Pastur}.

\section{Quantum face of the $M$-cube,  $(r,b,1)$}
\label{Sec:face}

On the quantum face, a generic Lindblad operator of Kossakowski rank $R_{\cL}$ is built from $R_{\cL}$ jump operators sampled independently from $\mathrm{eGinUE}_N(\tau)$, $\tau=1-b$, as described in Section~\ref{Sec:3}. The Kossakowski matrix is then normalized as ${\rm Tr}K=N$.

The matrix representation of the Lindbladian acting on the density matrices can be found by vectorizing the equation and using $\textup{vec}(A\rho B) = (A\otimes B^T)\textup{vec}(\rho)$. After vectorization the Lindbladian~\eqref{eq:Lindblad_jump} reads
\begin{equation}
\label{Lind1}
    \hat{\cL} = \Phihat -\frac{1}{2}\left( \Phidag(\oper)\otimes \oper + \oper \otimes \overline{\Phidag(\oper)} \right),
\end{equation}
where an operator representing an auxiliary map  $\Phi$ 
reads
$\Phihat = \sum_{\alpha}L_{\alpha}\otimes \overline{L_{\alpha}}$ and $\Phidag(\oper) = \sum_{\alpha} L_{\alpha}^{\dagger}L_{\alpha}$.

We now describe the four vertices of the upper, quantum, $q=1$, face of the $M$-cube.

\begin{itemize}  
[leftmargin=4ex,labelwidth=3ex,labelsep=1ex,align=left]

\item[\vtx{1}{1}{1}]  \textit{Vertex $(1,1,1)$}. This is where  completely random Lindblad operators of full Kossakowski rank, $R_{\cL}=N^2$, are located. Their spectra, after being rescaled, $\ell \to N(\ell+1)$, consist of the spectral bulk which is 
distributed over a lemon-shaped support~\cite{Timm1,Lemon19} and the leading eigenvalue $\ell=0$ corresponding to the invariant state. The density of the spectral bulk inside the lemon has been derived in Ref.~\cite{Lemon21}. Different variations of the ensemble were discussed in Refs.~\cite{COOG19,random1a}.
Upon the action of the  superdecoherence, this ensemble is mapped onto the classical vertex $(1,1,0)$; see Section~\ref{quant_class}.

\item[\vtx{0}{1}{1}]  \textit{Vertex $(0,1,1)$}. This is a vertex
where Lindblad operators with a fixed number $R_{\cL}$ of  jump operators are located. The ultimate case is an operator with a single jump operator. 

In the case (i), the ensemble of single-jump Lindblad operators was analyzed in Ref.~\cite{Can}. The support of the spectral bulk is characterized by a  tip, where the spectral gap closes. The spectral density displays a strong concentration near the tip. Most interestingly, the spectral support has a boundary in the form of the lemon -- but now unscaled and shifted by $-2$. It is noteworthy that, upon the action of superdecoherence~\cite{Lemon21}, a single generic jump operator $L=X$ yields the rates $S_{ij}=|X_{ij}|^2$, i.e., the generic classical ensemble~\eqref{eq:classical_generic} of full classical rank. Therefore, this vertex is mapped onto the classical vertex $(1,1,0)$, and not onto $(0,1,0)$.

The lemon shape of the spectral support is universal (up to rescaling) for any $R_{\cL}>1$
(see Appendix~\ref{App:lowrank}). %
The density inside, however, is strongly non-uniform and concentrated near the tip at $0$, in contrast to the spectra of full-rank Lindbladians at the vertex $(1,1,1)$. For a fixed rank $R_{\cL}>1$, the lemon is rescaled and shifted as
\begin{equation}
\mathrm{Lemon}_{R_{\cL}}=-\Big(1+\frac{1}{R_{\cL}}\Big)+\frac{1}{\sqrt{R_{\cL}}}\,\mathrm{Lemon},
\label{eq:lemon_m}
\end{equation}
which reaches the full-rank scale $1/N$ at $R_{\cL}=N^2$. Its right tip moves to $-(1-1/\sqrt{R_{\cL}})^2$, so the gap opens, and the density becomes more uniform as $R_{\cL}$ grows; see the right column of Fig.~\ref{fig:lowrank}. An analytical description of this density with RMT tools is an interesting challenge.

\item[\vtx{1}{0}{1}] \textit{Vertex $(1,0,1)$}. This is an ensemble of Lindblad operators of full rank, $R_{\cL}=N^2$,  
satisfying the  detailed balance condition~\cite{DetailedBalance2023}.  
Therefore, the spectrum of $\cL$ is real. 
In this case ensembles (i) and (ii) coincide and the spectral density of the ensemble was obtained in Ref.~\cite{DetailedBalance2023}. From the RMT perspective, these Lindblad operators can be modeled as 
\begin{equation*}
\widehat{\cL}'=N\left(\widehat{\cL}+\oper\right)\approx
\mathrm{GOE}_{N^2}
-\frac{1}{2}
\left(
H\otimes \oper_{N} 
+\oper_{N}\otimes \overline{H}\right),
\end{equation*}
with $H\in\mathrm{GUE}_N$ (this is Eq.~\eqref{eq:RMTmodelDense} at $b=0$).  $\Phidag(\oper)=\sum_\alpha L_\alpha^2$ is complex Hermitian, so its fluctuations are described by the GUE, although the spectral density of $H\otimes\oper+\oper\otimes\overline{H}$ is the same for the GOE and the GUE.

The spectral density of this random-matrix model is obtained as the free convolution of a Wigner semicircle with the classical convolution of two Wigner semicircles. The distribution can also be relatively well approximated by the real marginal of the unconstrained lemon spectrum~\cite{DetailedBalance2023}.

\item[\vtx{0}{0}{1}] \textit{Vertex $(0,0,1)$}. This is a habitat of Lindblad operators of rank $R_{\cL}=1$ satisfying the detailed balance condition. Therefore, the single jump operator $L$ is Hermitian,
$L^{\dagger} = L$, so that $\cL(\rho)
= -\frac{1}{2}[L,[L,\rho]]$. 
The spectrum of a Lindbladian is $\ell_{(jk)} = -\frac{1}{2}(x_j-x_k)^2$, where $\{x_j\}$ is the spectrum of $L$. Diagonal terms $\ell_{(jj)}$ yield an $N$-fold degenerate zero mode (so every density matrix diagonal in the eigenbasis of $L$ is a
stationary state), while all remaining eigenvalues are doubly degenerate. 

\begin{figure}[b]
\centering
\includegraphics[width=\columnwidth]{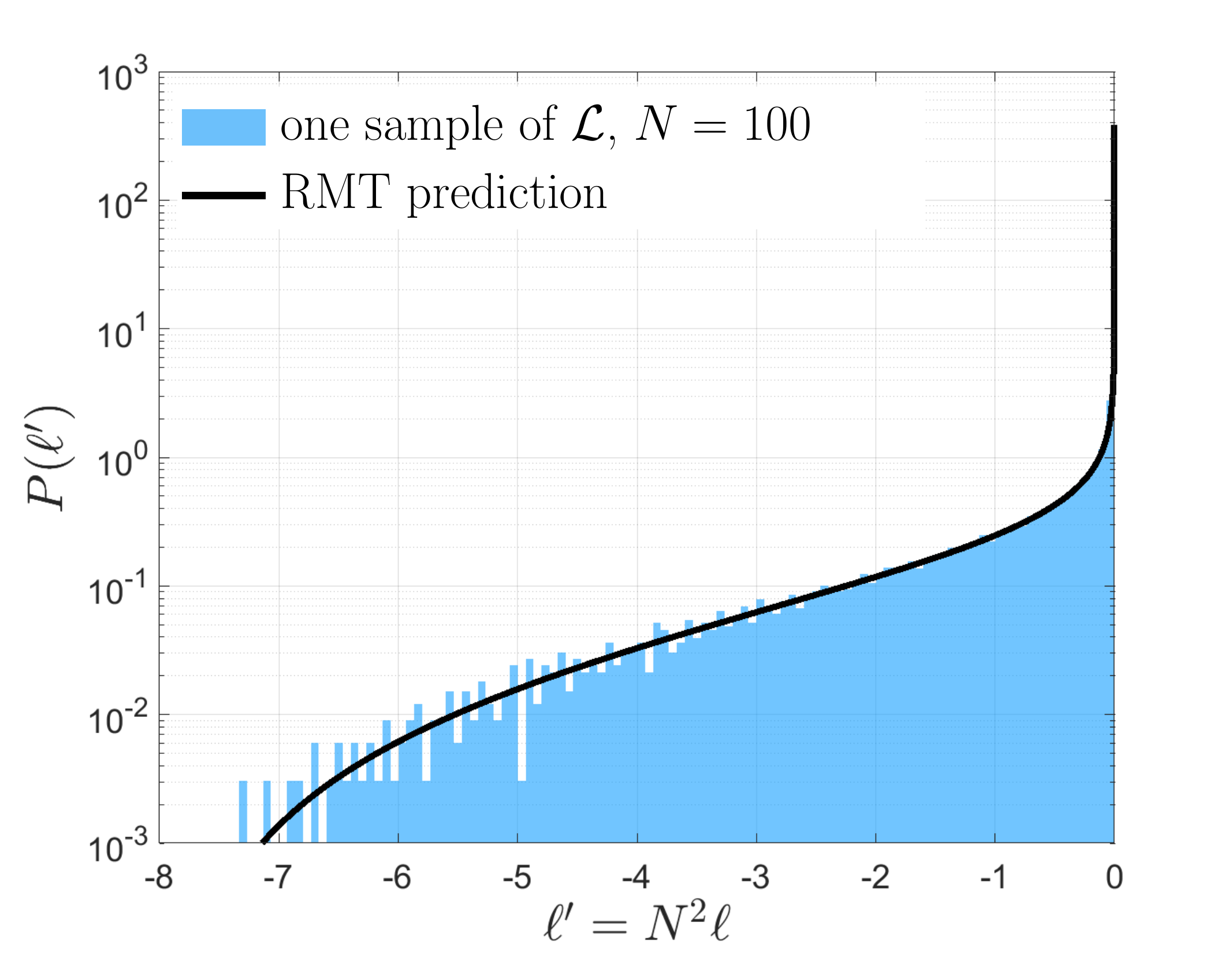} 
\caption{\textbf{Spectral density of the Lindblad operators at the vertex $(0,0,1)$.} The random Lindblad operator has a single Hermitian jump operator drawn from the GUE. The histogram shows the eigenvalues of one sampled operator with $N=100$, and the solid line shows the prediction of Eq.~\eqref{eq:dens001}. The plot uses the normalization ${\rm Tr}\,L^2=1/N$ and shows the rescaled eigenvalues $\ell'=N^2\ell$. They coincide with the eigenvalues in Eq.~\eqref{eq:dens001}, which is written for the normalization ${\rm Tr}\,K=N$ used in the text. 
The prediction describes the $N(N-1)$ non-zero eigenvalues and has a singularity at zero, $P(\ell')\propto|\ell'|^{-1/2}$.}
\label{fig:vertex001}
\end{figure}

Drawing $L$ from the GUE normalized as ${\rm Tr}L^2={\rm Tr}K=N$, its spectrum fills the semicircle on $[-2,2]$, and the $N(N-1)$ non-zero eigenvalues, $\ell=-\frac{1}{2}\Delta^2$ with $\Delta=x_j-x_k$, are distributed for $N\to\infty$ according to
\begin{equation}
\begin{aligned}
P(\ell)&=\frac{2\,f\!\left(\sqrt{2|\ell|}\right)}{\sqrt{2|\ell|}},\qquad -8\le\ell<0,\\
f(\Delta)&=\int \rho_{sc}(x)\,\rho_{sc}(x+\Delta)\,dx,
\end{aligned}
\label{eq:dens001}
\end{equation}
where $\rho_{sc}(x)=\sqrt{4-x^2}/(2\pi)$ is the Wigner semicircle and $f$ is the density of the difference of two independent semicircular variables. The factor $2$ accounts for $\pm\Delta$. For $\ell\to 0^-$, the density diverges as $P(\ell)\approx 16/(3\pi^2\sqrt{2|\ell|})$, since $f(0)=8/(3\pi^2)$. The $N$ zero modes carry the weight $1/N$; see Fig.~\ref{fig:vertex001}. Upon the action of the superdecoherence, the rates $S_{ij}=|L_{ij}|^2$ are symmetric and dense, so this vertex is mapped onto the classical vertex $(1,0,0)$.

\end{itemize}

\subsection{Analytical portrait of the full-rank edge}

At the full-rank edge of the quantum face, $R_{\cL}=N^2$, the last term in Eq.~\eqref{Lind1} can be modeled as $\Phidag(\oper)\approx\oper+N^{-1}H^{GUE}$, while $\Phihat$ consists of the rank-one term $|\psi^+\rangle\langle\psi^+|$, which yields the zero mode, and an elliptic matrix on the scale $N^{-1}$ (see Appendix~\ref{App:RMT}). For the bulk of the spectrum, the Lindbladian~\eqref{Lind1} is therefore modeled as
\begin{equation}
\begin{aligned}
    \hat{\cL} \approx{}& -\oper_{N^2} + \frac{1}{N}\bigg(C_{\tau^2}\\
    &- \frac{1}{2}\left(H^{GUE} \otimes \oper_N + \oper_N \otimes \overline{H^{GUE}}\right)\bigg).
\end{aligned}
    \label{eq:RMTmodelDense}
\end{equation}
With the parameter $\tau^2 = (1-b)^2$
 this model interpolates between the lemon-like distribution introduced in \cite{Lemon19} and the RMT model for random Lindbladians obeying the detailed balance~\cite{DetailedBalance2023}.

\begin{widebottomfigure}
\centering
\includegraphics[width=0.85\textwidth]{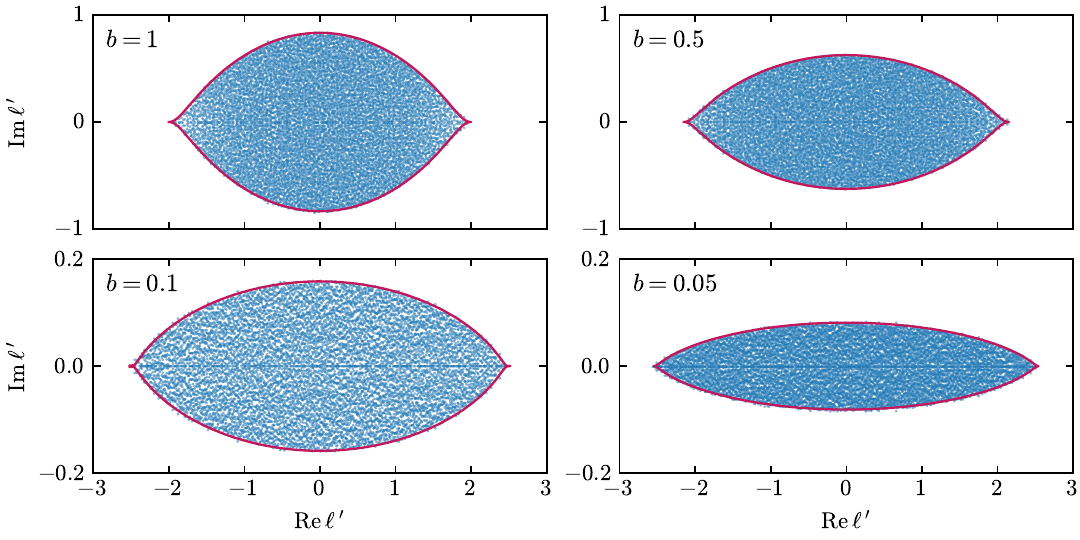}
\caption{\textbf{Spectra of rank-preserving Lindblad operators living on the edge $q=r=1$.} Random  full-rank, $R_{\cL}=N^2$, operators were sampled for $b=1$, $0.5$, $0.1$ and $0.05$. Blue dots show the rescaled eigenvalues $\ell'=N(\ell+1)$ of a single sample for $N=100$ (the zero eigenvalues are dropped). Pink lines show the contours given by Eqs.~\eqref{eq:borderline11}--\eqref{eq:GLemon}. As $b$ decreases, the spectral droplet flattens towards the real axis, and at $b=0$ the spectrum becomes real. Note the different vertical scales of the two rows. The corresponding eigenvalue densities  are shown in the upper row of Fig.~\ref{fig:Spectra}.
\label{fig:LemonInterpolation}
}
\end{widebottomfigure}

Lindblad operators determined by a Kossakowski matrix $K$
of full rank, $R_{\cL}=N^2$,  with completely random jump operators can be treated with the tools of free probability~\cite{Free1,Free2,Free3,Free4,Free5,Free6, Free7}.
The spectrum is centered at $-1$ and for $b>0$ forms a droplet of size $1/N$. Therefore, we consider the rescaled Lindbladian $\hat{\cL}' = N(\hat{\cL} + \oper)$.  The boundary of its spectrum is given by
\begin{equation}
z = u + (1-b)^2\ub + (1-b)^2 \frac{u G_{\cL}(u) - \ub G_{\cL}(\ub)}{u-\ub},  
\label{eq:borderline11}
\end{equation}
where $u$ is an auxiliary complex number that solves
\begin{equation}
G_{\cL}(u) - G_{\cL}(\ub ) + u-\ub = 0, 
\label{eq:borderline22}
\end{equation}
with
\begin{equation}
\begin{aligned}
 G_{\cL}(u) = 2u - \frac{2u}{3\pi}\bigg[&
(4-u^2)\, \mathrm{K}\!\left(\frac{4}{u^2}\right)\\
&+(4+u^2)\,\mathrm{E}\!\left(\frac{4}{u^2}\right) \bigg],
\end{aligned}
\label{eq:GLemon}
\end{equation}
where $\mathrm{K}$ and  $\mathrm{E}$ are the complete elliptic integrals of the first and second kind, respectively. 

\begin{figure*}[t]
\centering
\includegraphics[width=0.95\textwidth]{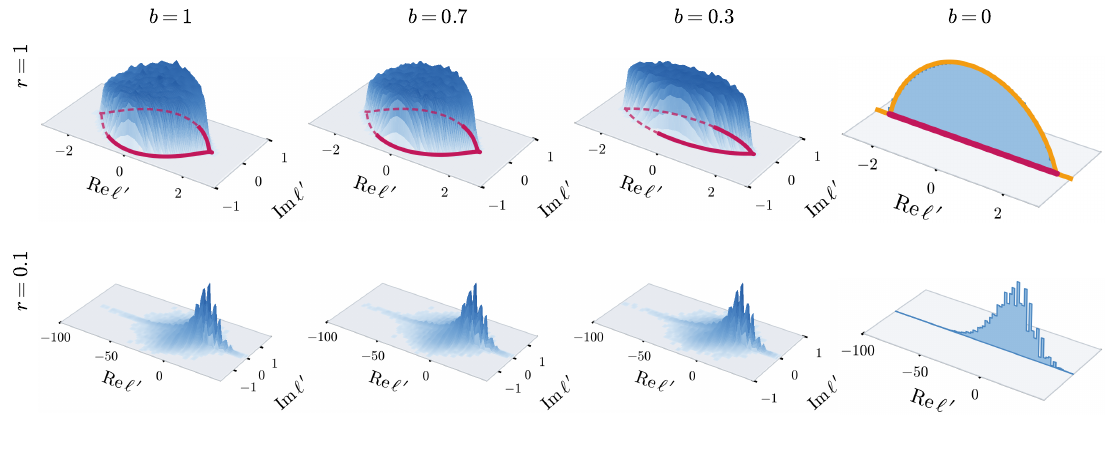}
\caption{\textbf{Spectral densities of random rank-preserving Lindblad operators living on the quantum face $q=1$.} Random Lindblad operators for $r=1$ (upper row) and $r=0.1$ (lower row) and four values of $b$. Each panel shows the density of the rescaled eigenvalues $\ell'=N(\ell+1)$ of $20$ random Lindbladians with $N=50$, with the stationary eigenvalue removed. For $b=0$ the spectrum is real and the histogram shows $P(\ell')$. In the upper row, $R_{\cL}=N^2$, the pink lines show the contours given by Eqs.~\eqref{eq:borderline11}--\eqref{eq:GLemon}. %
For $b=0$ the contour shrinks to the pink segment of the real axis, and the orange line shows the density given by Eqs.~\eqref{eq:SokhotskiPlemelj} and \eqref{eq:PasturHermitian}. In the lower row the jump operators are sparse, with a symmetric mask of $R_{\cL}=250$ entries (see Section~\ref{sec:mask}). %
\label{fig:Spectra}}
\end{figure*}

Note that \eqref{eq:borderline22} is invariant under conjugation. Therefore, despite being an equation in complex numbers, it yields one real constraint. As a consequence, its solutions form a pair of curves on a complex plane. At maximum breaking of detailed balance ($b=1$) equation \eqref{eq:borderline11} simplifies considerably
\cite{Lemon19}
 and the borderline of the spectrum is given by solutions of \eqref{eq:borderline22}. However, for $b<1$ these solutions are deformed in a non-trivial way. Fig.~\ref{fig:LemonInterpolation} presents the shapes of the droplets as the symmetry-breaking parameter is varied. It compares the boundary with the eigenvalues of a single random Lindbladian with $N=100$, which shows that already one realization fills the predicted droplet. The upper row of Fig.~\ref{fig:Spectra} complements this picture with the density of eigenvalues, averaged over an ensemble of random Lindbladians with $N=50$.

\widebottomspace

With the detailed balance imposed ($b=0$) the spectrum of the Lindbladian is real. In such a case the density of eigenvalues can be obtained from the Green's function via the 
Sokhotski--Plemelj formula \begin{equation}
    \rho(x) = -\frac{1}{\pi} \lim_{\varepsilon\to 0} \textup{Im}\, G(x+i\varepsilon).
\label{eq:SokhotskiPlemelj}
\end{equation}
At $b=0$ the elliptic matrix in \eqref{eq:RMTmodelDense} reduces to GOE and the Green's function solves the Hermitian Pastur equation 
\begin{equation}
    G_{\cL}(z-G(z))=G(z),
\label{eq:PasturHermitian}
\end{equation}
with $G_{\cL}$ given by \eqref{eq:GLemon}.
The ensemble densities of the spectra on the quantum face are shown in Fig.~\ref{fig:Spectra}. In its upper row ($r=1$) the densities for $b>0$ are bounded by the curves of Eqs.~\eqref{eq:borderline11}--\eqref{eq:GLemon}, the same curves as in the single realizations of Fig.~\ref{fig:LemonInterpolation}, while for $b=0$ the histogram of the real spectrum agrees with the density obtained from Eqs.~\eqref{eq:SokhotskiPlemelj} and \eqref{eq:PasturHermitian}. Its lower row shows the spectra for sparse jump operators with $r=0.1$, which are discussed in Section~\ref{sec:sparseRMT}.

\section{Transition from quantum to classical face by superdecoherence}
\label{quant_class}

Having analyzed both faces separately, we now connect them by superdecoherence. The quantumness parameter defines the strength of superdecoherence, %
\begin{equation}
\tilde K(q)=q\,K+(1-q)\,K_{\rm diag} ,\qquad q\in[0,1],
\label{eq:Kq}
\end{equation}
\begin{figure*}[t]
\centering
\includegraphics[width=0.85\textwidth]{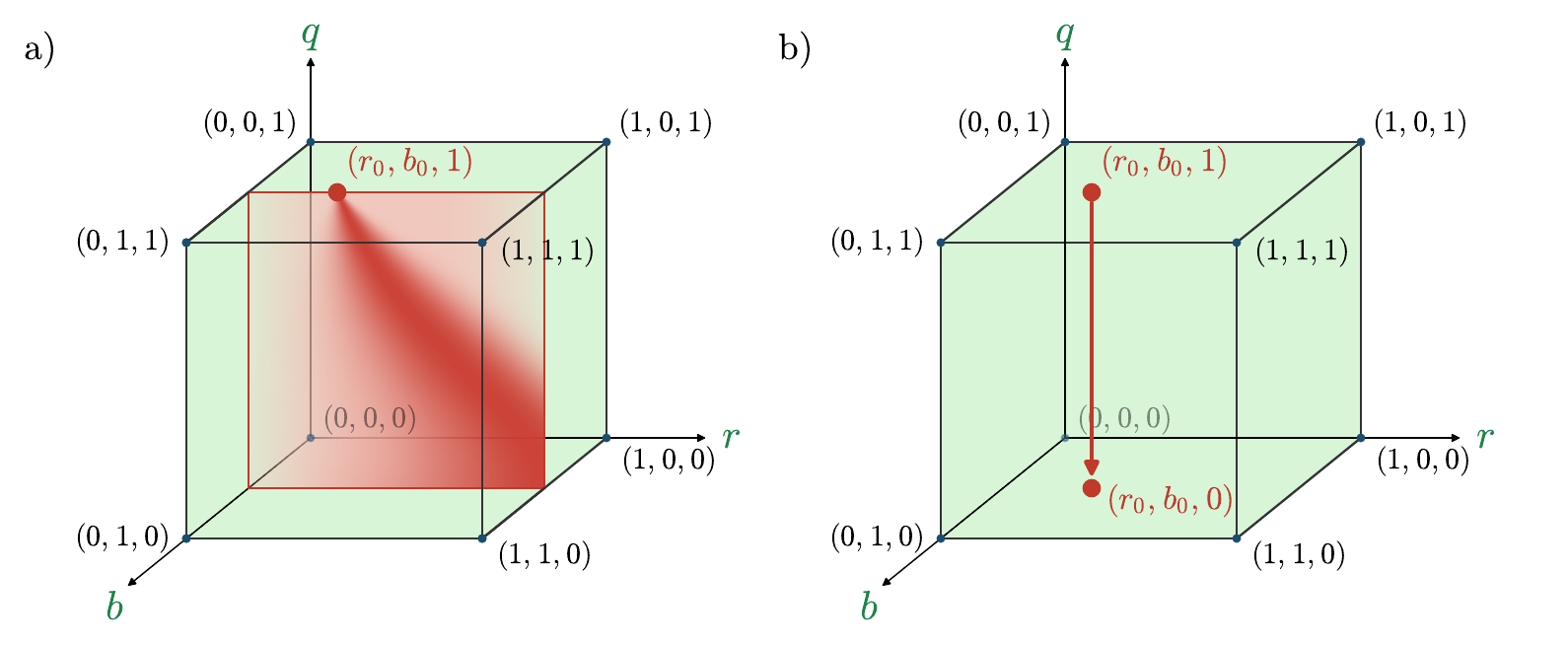}
\caption{\textbf{Superdecoherence acting in the $M$-cube.} a)~If we start from a generic Lindblad operator at $(r_0,b_0,1)$ on the quantum face, the parameter $b$ is preserved (in the statistical sense) under the action of superdecoherence, Eq.~\eqref{eq:Kq}, so the decohered Lindbladians stay in the plane $b=b_0$. Formally, the rank becomes full for any $q<1$, but the jump operators are not statistically equivalent and so the effective rank, Eq.~\eqref{eq:reff} (encoded by the intensity of the red shading on the vertical plane), can be introduced. It stays close to $r_0$ just below the quantum face and, as $q$ decreases, bends towards full rank, reaching the point $(1,b_0,0)$ on the full-rank edge at $q=0$. %
b)~Rank-preserving ensemble of Markov generators. All jump operators are supported on the same $R_{\cL}$ matrix units, and superdecoherence moves the generator straight down, from $(r_0,b_0,1)$ to $(r_0,b_0,0)$.}
\label{fig:superdecoherence}
\end{figure*}
where, as in Eq.~\eqref{decoher}, $K_{\rm diag}$ is the diagonal part of the Kossakowski matrix $K$ in the basis of matrix units $\{E_{ij}\}$. The entries $K_{ij,ij}=\sum_{\alpha}|(L_\alpha)_{ij}|^2$ with $i\neq j$ are the classical rates $S_{ij}$ that survive at $q=0$, while the entries with $i=j$ describe pure dephasing and drop out of the Kolmogorov operator. In short, the off-diagonal elements of $K$, which carry the quantum coherences, are suppressed uniformly by the factor $q$.

Ideally, decreasing $q$ at fixed $(r,b)$ would move a generator along a vertical line of the cube, from a point on the quantum face down to the classical point below it. We show below that this is true for the symmetry-breaking parameter $b$, but not for the rank, and then discuss what can be done about the rank. The two scenarios are sketched in Fig.~\ref{fig:superdecoherence}.

\subsection{What superdecoherence preserves (and what it does not)}
\label{sec:rank}

The parameter $b$ survives superdecoherence. At $b=0$ this is exact and the detailed balance condition $K^T=K^F$ implies $K_{ij,ij}=K_{ji,ji}$, so $K_{\rm diag}$, and hence every $\tilde K(q)$, satisfies the same condition. The face $b=0$ is mapped onto itself and the spectrum stays real for all $q$.

For $0<b<1$ the parameter is preserved in the statistical sense. The coherent part of $\tilde K(q)$ is that of $K$ multiplied by $q$, so its elliptic structure, set by the correlation $\langle L_{ij}L_{ji}\rangle=(1-b)\langle|L_{ij}|^2\rangle$ of the matrix elements of the jump operators, is untouched; only its weight decreases. The rates inherit this correlation. For Gaussian jump operators the forward and backward rates, $S_{ij}$ and $S_{ji}$, are correlated with the coefficient $(1-b)^2$, which is exactly the correlation $\tau^2=(1-b)^2$ that defines $b$ on the classical face, Eq.~\eqref{eq:classical_generic}. On average, a decohered generator thus stays at the same value of $b$, all the way down to the classical face. This is a statement about the ensemble rather than about every single generator: for example, jump operators with $|L_{ij}|=|L_{ji}|$ and random phases are not Hermitian, $b>0$, but decohere to symmetric rates, $b=0$.

The rank behaves very differently. Strictly speaking, any suppression of the off-diagonal elements of the Kossakowski matrix $K$, however small, makes it of full rank. Indeed, $\tilde K(q)\ge(1-q)K_{\rm diag}$, and for dense jump operators all $N^2$ diagonal entries of $K$ are positive, so $\tilde K(q)$ is positive definite for every $q<1$. (More generally, for $q<1$ the rank of $\tilde K(q)$ equals the number of non-vanishing diagonal entries of $K$, i.e., the size of the union of the supports of all jump operators.) A Lindblad operator of any rank is therefore formally thrown onto the plane $r=1$ immediately (see Fig.~\ref{fig:superdecoherence}a), and at $q=0$ it becomes a dense Kolmogorov operator with $R_{\cK}=N(N-1)$ on the edge $(1,b,0)$.

This jump, however, is a result of counting all non-zero eigenvalues. The decohered generator can be written with $R_{\cL}$ strong jump operators, $\sqrt{q}\,L_\alpha$, and $N^2$ weak ones, $\sqrt{(1-q)K_{ij,ij}}\;E_{ij}$. With ${\rm Tr}K=N$, the squared Hilbert--Schmidt norm of a strong operator is typically $qN/R_{\cL}$, while that of a weak one is of order $(1-q)/N$. The new jump operators are thus far from statistically equivalent to the old ones, and it is natural to count them with their weights. A convenient measure is the participation ratio of the eigenvalues of $\tilde K(q)$,
\begin{equation}
R_{\rm eff}(q)=\frac{\big({\rm Tr}\,\tilde K(q)\big)^2}{{\rm Tr}\,\tilde K(q)^2}=\frac{\|\tilde K(q)\|_1^2}{\|\tilde K(q)\|_2^2},
\label{eq:Reff}
\end{equation}
which equals $R_{\cL}$ for $R_{\cL}$ jump operators of equal norm and counts weak operators only partially. Since ${\rm Tr}\,\tilde K(q)={\rm Tr}\,K$ and ${\rm Tr}(KK_{\rm diag})={\rm Tr}\,K_{\rm diag}^2$, one has ${\rm Tr}\,\tilde K(q)^2=q^2\,{\rm Tr}\,K^2+(1-q^2)\,{\rm Tr}\,K_{\rm diag}^2$. For the Wishart-type ensemble with $1\ll R_{\cL}\ll N^2$, ${\rm Tr}\,K^2\simeq N^2/R_{\cL}$ and ${\rm Tr}\,K_{\rm diag}^2\simeq 1$. Hence the relative effective rank, $r_{\rm eff}(q)\simeq R_{\rm eff}(q)/N^2$, evolves as
\begin{equation}
r_{\rm eff}(q)\simeq\frac{r}{q^2+(1-q^2)\,r},
\label{eq:reff}
\end{equation}
where $r\simeq R_{\cL}/N^2$. It changes continuously, from $r$ at $q=1$ to $1$ at $q=0$. It also stays close to $r$ just below the quantum face, grows as $r/q^2$, and approaches the full rank only when $q^2\lesssim r$, i.e., for $q\lesssim\sqrt{R_{\cL}}/N$. This is illustrated in Fig.~\ref{fig:superdecoherence}a, where the red shading follows Eq.~\eqref{eq:reff} and bends from $(r_0,b_0,1)$ to the full-rank point $(1,b_0,0)$ of the plane $b=b_0$. 

At the end point of this process all off-diagonal rates are non-zero, wherever it starts, but the distribution of the rates depends on the starting point. A single generic jump operator, $L=X$, decoheres to the generic classical ensemble~\eqref{eq:classical_generic} with exponential rates and spectral scale $N^{-1/2}$. The full-rank generator at $(1,b,1)$ ends on the same classical edge, but with self-averaging rates and spectral scale $N^{-3/2}$; see Eq.~\eqref{eq:Kolmogorov_dense}. Both quantum edges, $r=0$ and $r=1$, are thus mapped by generic generators onto the same classical edge, and the classical edge $(0,b,0)$ cannot be reached by decohering generic generators.

The motion in the opposite direction, from the classical to the quantum face, can be realized via \textit{coherification}~\cite{KCPZ18}.  A given Kolmogorov operator has many quantum preimages, and their Kossakowski rank can be much smaller than $R_{\cK}$. For example, a single unitary jump operator equal to a permutation matrix $P$ has rank $R_{\cL}=1$ and decoheres to $\cK=P-\oper$, with $R_{\cK}=N$ for a permutation without fixed points. We discuss the action of coherification
inside the $M$-cube in Section~\ref{sec:alongTransition}.

To move along a vertical line, with the same rank at every $q$, the sparsity has to be built into the jump operators from the start. This is what we do next.

\subsection{Rank-preserving ensembles}
\label{sec:mask}

Superdecoherence acts in a fixed basis, that of the matrix units $E_{ij}$. It removes the coherences between them but cannot create new non-zero matrix elements of the jump operators. If all jump operators are supported on the same set of $R_{\cL}$ matrix units, then $K$, $K_{\rm diag}$, and every $\tilde K(q)$ live on the same $R_{\cL}$-dimensional subspace, and the rank stays equal to $R_{\cL}$ for all $q$. At $q=0$ the off-diagonal entries among them, $K_{ij,ij}$ with $i\neq j$, become the classical rates, while the entries $K_{jj,jj}$ describe pure dephasing and do not enter $\cK$. The generator then moves straight down the cube, as shown in Fig.~\ref{fig:superdecoherence}b.

This is, of course, a severe restriction. A generic jump operator has all $N^2$ matrix elements non-zero, and requiring $N^2-R_{\cL}$ of them to vanish in a prescribed basis is a non-generic condition. On the quantum face, rank-preserving generators therefore form a subset of measure zero among all generators with the same $(r,b)$. Moreover, the condition refers to one particular basis, the one in which superdecoherence is performed, while the generic ensembles of Section~\ref{Sec:face} are invariant under unitary changes of basis. The rank-preserving ensembles are thus not representative of the quantum face. They are a special family, chosen to enforce strict vertical transition between quantum and classical faces. Only at $r=1$ is the restriction void, and there the two cases (i) and (ii) coincide.

We implement this idea with a random mask. 
For a given rank $1 \leqslant R_{\cL} \leqslant N^2$, we form a symmetric $N \times N$ mask matrix $M$ determining the sparsity structure 
with exactly $R_{\cL}$ non-zero elements. The elements equal to one are selected randomly and iteratively, starting with the zero matrix. At each iteration step, from a set of zero elements, we select one that becomes $1$. If this element is not on the diagonal, its symmetric counterpart is set to $1$ as well. The procedure is repeated until we have exactly $R_{\cL}$ elements equal to $1$. If, in the last step,
the number $R_{\cL}$ is exceeded by one, 
a single, randomly chosen, non-zero diagonal entry is set to zero. Alternatively, the final non-zero entry can be placed on a randomly chosen diagonal element that is still zero.

\begin{figure*}[t]
\centering
\includegraphics[width=0.68\textwidth]{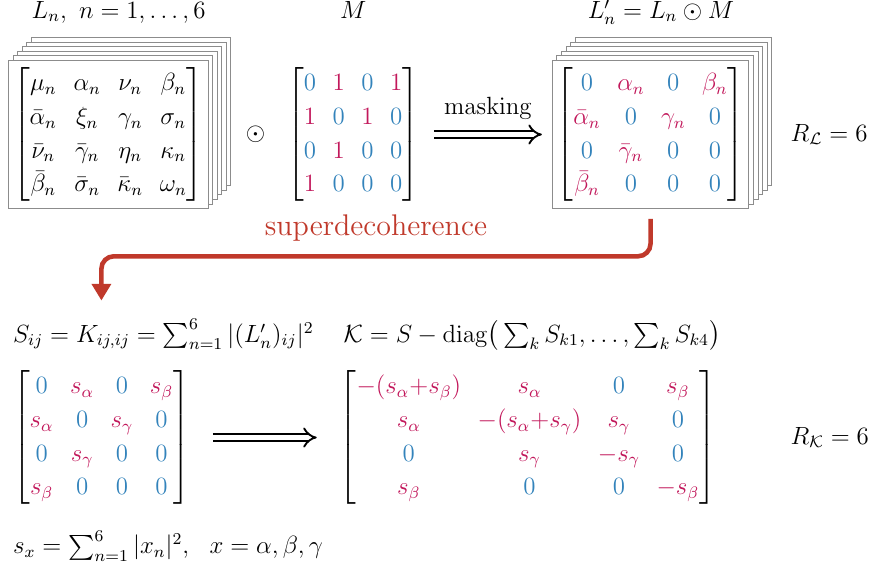}
\caption{\textbf{Construction of a rank-preserving Kolmogorov operator with a mask.} Six independent jump operators $L_n$ (here Hermitian, as for $b=0$), are multiplied entrywise by the same symmetric $0/1$ mask $M$ with six non-zero entries, which gives the sparse jump operators $L'_n=L_n\odot M$. Superdecoherence keeps only the diagonal entries of the Kossakowski matrix, $S_{ij}=K_{ij,ij}=\sum_{n}|(L'_n)_{ij}|^2$. They become the rates of the Kolmogorov operator $\cK=S-{\rm diag}(\sum_k S_{k1},\dots,\sum_k S_{kN})$. %
Superdecoherence preserves the pattern of zeros of $L'_n$, and the mask has no diagonal entries, so the two ranks are equal, $R_{\cL}=R_{\cK}=6$. %
}
\label{fig:mask}
\end{figure*}

To sample a single jump operator,
we generate a random matrix $X$ of size $N$
from the elliptic ensemble $\mathrm{eGinUE}_N(\tau)$, $\tau=1-b$,
and form the Hadamard (entrywise) product, by using the mask, $M \odot X$.
To construct the Kossakowski matrix $K$,
we repeat this construction with $R_{\cL}$ independent matrices $X^{\alpha}$
to get a collection of jump operators, 
$L_{\alpha}=M \odot X^{\alpha}$ with $\alpha=1,\dots , R_{\cL}$.
 The jump operators are then vectorized column-wise and stacked in a rectangular 
 $N^2\times R_{\cL}$ matrix $Y$. The positive semidefinite matrix $YY^{\dagger}$ 
 is of rank $R_{\cL}$ and can be further rescaled
 to obtain the  Kossakowski matrix,
 $K= N\; YY^{\dagger} /{\tr}(YY^{\dagger})$,  
 which ensures the normalization $\tr K = N$. The construction is sketched in Fig.~\ref{fig:mask}.

The construction yields a matrix $K$ that can be written in a block form of size $R_{\cL}\times R_{\cL}$ in the basis $\{E_{ij}\}$. This is achieved by constructing jump operators that are sparse in the same basis as the superdecoherence is performed. This construction also guarantees that the sparsity of the Kossakowski matrix, that is the  number of non-zero elements in each row, which is the same as the matrix rank, corresponds to the sparsity of the matrix defining the Kolmogorov operator. Moreover, the $\cK$ matrix shares the same sparsity structure as the jump operators.
At $q=0$ the decohered Kossakowski matrix has $R_{\cL}$ non-zero entries $S_{ij}$ placed on the mask, so the classical rank is $R_{\cK}=R_{\cL}-n_d$, where $n_d\le N$ is the number of diagonal entries of the mask (pure-dephasing channels that do not enter $\cK$). The quantum and classical relative ranks therefore coincide up to corrections of order $1/N$.

Note also that, in the statistical sense, the ellipticity parameter $\tau$ is preserved by a symmetric Hadamard mask. Yet, obviously, matrices $L_{\alpha}$ are no longer members of the standard elliptic ensemble~\cite{Akemann2023} (see also Appendix~\ref{App:RMT} for a more detailed discussion).

Kolmogorov operators with $R_{\cL}=1$ (that are trivial) are not produced by the above construction. Due to the symmetry of the mask, a jump operator with one non-zero element has to be diagonal. Such a jump operator generates pure dephasing. It damps the coherences $\rho_{jl}$, $l\neq j$, and leaves the populations unchanged. Its Kossakowski matrix is already diagonal, so superdecoherence does not change it, but the corresponding Kolmogorov operator vanishes, $\mathcal{K}=0$. The minimal Kossakowski rank to leave non-trivial Kolmogorov operators 
is therefore $R_{\cL,{\rm min}}=2$ and 
$r_{\rm min} = 1/(N^2-1)$. These Kolmogorov operators have a single symmetric pair of rates in the whole matrix. Sparse Kolmogorov operators with a fixed number of non-zero rates in every row and column were studied in detail in Ref.~\cite{Nakerst2023}.
The value $R_{\cL,{\rm min}}=2$ relies on the symmetric mask, which is needed to define the ellipticity for $b<1$. At $b=1$ a non-symmetric mask is admissible, and then the rank $R_{\cL}=1$ allows a single off-diagonal jump operator $L=kE_{ab}$, $a\neq b$, which decoheres to a Kolmogorov operator with a single rate; see below.

\subsection{Vertices of the restricted $M$-cube}
\label{sec:restricted}

As shown in the previous section, the vertical `elevator' works only for the ensembles of case (ii). We now list the vertices once more for these ensembles, first the quantum vertices, where the restriction has to be imposed, and then the classical vertices, which inherit it.

\begin{itemize}[leftmargin=4ex,labelwidth=3ex,labelsep=1ex,align=left]
\item[{\vtx[0.6em]{1}{1}{1}\vtx[0.6em]{1}{0}{1}}] \textit{Vertices $(1,0,1)$ and $(1,1,1)$.} At full rank the mask is trivial and the cases (i) and (ii) coincide, as noted for the vertex $(1,0,1)$ in Section~\ref{Sec:face}. No restriction is needed, and the vertical line ends at the classical edge $(1,b,0)$ with self-averaging rates.

\item[\vtx{0}{1}{1}] \textit{Vertex $(0,1,1)$.} In the ultimate case (ii), we have an ensemble of Lindbladians with a single jump operator with only one non-zero element, which for a symmetric mask must be on the diagonal, $L=kE_{jj}$. It acts non-trivially only on the matrix units $E_{jl}$ and $E_{nj}$, $\mathcal{L}(E_{jl})=-\frac{|k|^{2}}{2}\,E_{jl}$ and $\mathcal{L}(E_{nj})=-\frac{|k|^{2}}{2}\,E_{nj}$, $l,n\neq j$. The spectrum consists of two eigenvalues only, $\ell =0$ (of multiplicity $N^2-2(N-1)$)
and $\ell =-\frac{|k|^2}{2}$ (of multiplicity $2(N-1)$). With the normalization ${\rm Tr}K = N$, the latter eigenvalue becomes $-\frac{N}{2}$. Note that,  being fully decohered, these Lindbladians result in trivial Kolmogorov operators, $\cK = \mathbf{0}$.
If the non-symmetric mask is admitted at $b=1$, the jump operator $L=kE_{ab}$, $a\neq b$, is also allowed. Its spectrum is $\{0^{((N-1)^2)},(-\frac{|k|^2}{2})^{(2(N-1))},-|k|^2\}$, i.e., $\{0,-N/2,-N\}$ for ${\rm Tr}K=N$, and it decoheres, with the rank $R_{\cL}=1$ preserved, to the classical single-rate Kolmogorov operator at the vertex $(0,1,0)$ of Section~\ref{sec:classical}.

\item[\vtx{0}{0}{1}] \textit{Vertex $(0,0,1)$.}
In the case (ii), the ensemble is identical to the one at the vertex $(0,1,1)$, with the only constraint that the constant $k$ has to be real now (a fact that is irrelevant for the spectra).
A Hermitian jump operator cannot have a single off-diagonal element, so the off-diagonal option available at $b=1$ is excluded here.

For the minimal non-trivial rank, $R_{\cL}=2$, a symmetric mask with a single off-diagonal pair gives two jump operators, $L_\alpha=x_\alpha E_{ab}+y_\alpha E_{ba}$, $\alpha=1,2$, with generic complex $x_\alpha,y_\alpha$ for $b=1$ and $y_\alpha=\overline{x}_\alpha$ (Hermitian $L_\alpha$) for $b=0$. Their Kossakowski matrix is a generic $2\times 2$ block of rank $R_{\cL}=2$, so $r_{\rm min}=1/(N^2-1)$ is preserved down to $q=0$.
\end{itemize}

The classical vertices inherit these restrictions.

\begin{itemize}[leftmargin=4ex,labelwidth=3ex,labelsep=1ex,align=left]
\item[{\vtx[0.6em]{1}{1}{0}\vtx[0.6em]{1}{0}{0}}] \textit{Vertices $(1,0,0)$ and $(1,1,0)$.} The rates are dense in both cases (i) and (ii), which differ only in the distribution of the rates, exponential in the case (i) and self-averaging in the case (ii).

\item[\vtx{0}{1}{0}] \textit{Vertex $(0,1,0)$.}
In the case (ii), a non-trivial symmetric mask selects exactly one off-diagonal symmetric pair, $(a,b)$ and $(b,a)$, $a\neq b$. Hence the two jump operators have the form
$L_\alpha = x_\alpha E_{ab} + y_\alpha E_{ba},
\qquad \alpha=1,2$. After the complete  (super)decoherence, only the diagonal Kossakowski entries $
s_{ab} := K_{ab,ab} = \sum_{\alpha=1}^{2} |x_\alpha|^2$, $s_{ba} := K_{ba,ba} = \sum_{\alpha=1}^{2} |y_\alpha|^2
$ survive. After the normalization $\operatorname{Tr} K = N$, we have $s_{ab}+s_{ba}=N$. So, up to a state relabeling, the corresponding Kolmogorov operator is 
\begin{equation}
\cK
=
\begin{pmatrix}
-s_{ba} & s_{ab}\\
s_{ba} & -s_{ab}
\end{pmatrix}
\oplus \mathbf{0}_{N-2}.
\end{equation}
Its spectrum is $\{\,0,\,-(s_{ab}+s_{ba})\,\}\cup\{0\}^{N-2}=\{\,0^{(N-1)},\,-N\,\}$.

\item[\vtx{0}{0}{0}] \textit{Vertex $(0,0,0)$.} For Hermitian jump operators, $y_\alpha=\overline{x}_\alpha$, one has $s_{ab}=s_{ba}=N/2$, and the decohered Kolmogorov operator is a single symmetric two-state block, $\cK=\frac{N}{2}\left(\begin{smallmatrix}-1&1\\1&-1\end{smallmatrix}\right)\oplus\mathbf{0}_{N-2}$, with the spectrum $\{0^{(N-1)},-N\}$. With the total rank $R_{\cL}=2$ only one pair of states is coupled.
\end{itemize}

To summarize, rank preservation confines the jump operators at the quantum vertices $r\to 0$ to one or two matrix units, and the Kolmogorov operators below them consist of a single transition or a single two-state block. These classical ensembles differ from the generic ones that approach the same vertices as $N\to\infty$, see Section~\ref{sec:classical}, which have $O(N)$ rates forming, for one rate per column, random mappings or random matchings. On the edge $r=1$ the cases (i) and (ii) have the same set of non-zero rates, but the distributions of the rates are different.

\subsection{Random-matrix models for sparse rank-preserving ensembles}
\label{sec:sparseRMT}

\begin{figure}[t]
\centering
\includegraphics[width=\columnwidth]{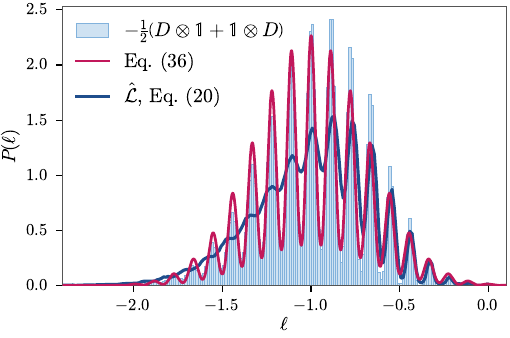} 
    \caption{\textbf{Spectral density of the rank-preserving ensemble of Lindblad operators obeying detailed balance.} The density is estimated with $200$ randomly sampled Lindblad operators at $b=0$, where the spectrum is real, for $N=40$ and $R_{\cL}=180$. The blue line shows the density of the eigenvalues $\ell$ of $\hat{\cL}$, Eq.~\eqref{Lind1}. The histogram shows the eigenvalues of $-\frac{1}{2}\left(D\otimes\oper+\oper\otimes D\right)$, where $D$ is the diagonal part of $\Phidag(\oper)$ in Eq.~\eqref{Lind1}. The pink line shows the density of $-\frac{1}{2}(d_i+d_j)$ for independent diagonal entries $d_i$ distributed according to the model~\eqref{eq:PdiagApprox}. The spacing between neighboring peaks is $N/(2R_{\cL})$.}
\label{fig:sparse_density}
\end{figure}

To describe the spectra of rank-preserving random Lindbladians, we construct an RMT model. This model is valid for $R_{\cL}\gg 1$, as it utilizes the central limit theorem. 
The dynamics driven by highly sparse (i.e. low $R_{\cL}$) jump operators reduces to dynamics within disjoint subsets of elements of the density matrix. 
This is a consequence of the fact that the sparsity mask $M$ defines the connectivity structure between elements of $\rho$. This mask represents an adjacency matrix of Erd\H{o}s--R{\'e}nyi random graphs that undergo a percolation transition at $R_{\cL}\sim N$. Below this threshold the graph decouples into disjoint subgraphs, while at the percolation threshold a giant component emerges 
and this is the regime of our interest.

In the first step, we generate a random $N\times N$ symmetric mask matrix $M$ with $R_{\cL}$ elements equal to $1$, following the procedure described earlier. This matrix will appear repeatedly in the effective random-matrix models describing the spectra 
of Lindbladians and Kolmogorov operators.

The first term in the Lindbladian (\ref{Lind1})
we model with random matrices as
\begin{equation}
    \Phihat \approx \Phihat^{M}+ \frac{1}{\sqrt{R_{\cL}}} (M\otimes M) \odot C_{\tau^2} .
    \label{eq:ModelPhiHat}
\end{equation}

Here $\odot$ denotes Hadamard (entry-wise) product, while 
 $C_{\tau^2}$ with $\tau = (1-b)$
is a random matrix drawn from the real elliptic ensemble with ellipticity parameter $\tau^2$. Its elements are Gaussian and independent  up to correlations between elements on the opposite sides of the diagonal determined by the condition
  $\< C_{ij}C_{ji}\> = \tau^2 \<|C_{ij}|^2\>$, where $C\equiv C_{\tau^2}$.
  Note that, since $\Phihat$ is quadratic in jump operators, the ellipticity parameter $\tau$ enters this definition with a second power, in contrast to the
earlier notion of the random matrix $X$ defining jump operators. 
The elliptic matrix is normalized to $\<|C_{ij}|^2\> = N^2/R_{\cL}^2$,
so that when combined with the mask, the overall term is on the scale $O(1)$ for large $N$ and $R_{\cL}$. The overall scaling is captured by the $R_{\cL}^{-1/2}$ factor.
 This model interpolates between 
 an initially GOE matrix made sparse by the masking procedure
  ($b=0$, $r<1$) and 
  an initially real Ginibre matrix ($b=1$)
  with a non-trivial sparsity structure induced by the mask $M$.

  Once the mask $M$ is fixed, the first component, $\Phihat^{M}$, does not include randomness. It is highly sparse and its only non-zero elements are $\Phihat^{M}_{ii,jj} = \frac{N}{R_{\cL}}M_{ij}$. Due to the symmetry of the mask, $\Phihat^{M}$ is also symmetric.

The second term in the Lindbladian needs to be decomposed into diagonal ($D$) and off-diagonal ($A$) parts as $\Phidag(\oper) = A + D$.  This is a consequence of the sparsity in jump operators that leads to different scaling of diagonal and off-diagonal elements. The off-diagonal 
 part $A$  is modeled as
\begin{eqnarray}
    A_{ij} \approx \frac{\gamma}{\sqrt{R_{\cL}}} \sqrt{(M^2)_{ij}} H^{GUE}_{ij}.
    \label{eq:OffdiagModel}
\end{eqnarray}
Here the GUE matrix has its diagonal removed and the spectrum of the off-diagonal model is on the scale $\mathcal{O}( R_{\cL}^{-1/2})$. 
The coefficient $\gamma = N^{3/2}/R_{\cL}$ absorbs the effects of non-trivial element-wise rescaling induced by the mask matrix, so that the remaining component of the model is on the scale of $\mathcal{O}(1)$. 

The diagonal part $D$ is modeled by the mixture of Gaussians weighted by probabilities from the binomial distribution,
\begin{equation}
\begin{aligned}
P_D(x) = \sum_{k=0}^{N}& {N \choose k}\, p^k(1-p)^{N-k}\\
&\times P_{\mathcal{N}}\!\left(\frac{kN}{R_{\cL}}, \frac{N\sqrt{k}}{R_{\cL}^{3/2}},x\right),
\end{aligned}
\label{eq:DiagonalBinomial}
\end{equation}
where $P_{\mathcal{N}}(\mu,\sigma,x)$ is the density of a normal distribution with mean $\mu$ and standard deviation $\sigma$. The binomial part originates from the distribution of the number of non-zero elements in a column of the mask matrix, with probability $p=R_{\cL}/N^2\approx r$ that a given element of the mask is non-zero.

For not so small $r$ and not too close to 1,  the formula above can be further simplified, using the approximation of the binomial distribution by a Gaussian. Additionally, while the variance of the Gaussian components changes with $k$, most of the terms in the sum are suppressed by the decaying binomial weights, except for a few components close to the mean of the binomial distribution, where the variance of the Gaussian components can be approximated as constant. Therefore, the density can be approximated by
\begin{equation}
\begin{aligned}
P_D(x) \approx{}& \frac{N}{R_{\cL}}\, P_{\mathcal{N}}(1,\sigma_{env},x)\\
&\times\sum_{k=-\infty}^{\infty} P_{\mathcal{N}}\!\left(k\frac{N}{R_{\cL}},\sigma_{loc},x\right),
\end{aligned}
\label{eq:PdiagApprox}
\end{equation}
where $\sigma_{loc}^2=N/R_{\cL}^2$ is the variance of the local Gaussians, while $\sigma_{env}^2 = \frac{N}{R_{\cL}}-\frac{1}{N}$ is the variance of the enveloping Gaussian distribution.  
The prefactor $N/R_{\cL}$ is the spacing between neighboring local Gaussians, which ensures the normalization of $P_D$.
Note that the model for $\Phidag(\oper)$ is insensitive to the symmetry-breaking parameter $b$. This shows that the previous results with the same model for the maximally asymmetric case~\cite{Lemon19} and the detailed balance~\cite{DetailedBalance2023} extend also to the sparse model.

The justification of the approximations leading to the random-matrix models is presented in Appendix~\ref{App:RMT}. The above model shows that $\Phidag(\oper)$ is centered at $1$, meaning that the Lindblad spectrum  concentrates around $-1$. The diagonal part of $\Phidag(\oper)$ is real and spread on the scale of $\sigma_{env}$, which can be approximated by $\sqrt{N/R_{\cL}}$ for $R_{\cL}\ll N^2$. This is in contrast to the random part of $\Phihat$ and the off-diagonal part of $\Phidag(\oper)$, which are on the scale of $R_{\cL}^{-1/2}$. The deterministic part $\Phihat^{M}$ is also on the scale of $\sigma_{env}$, but it acts only on the $N$-dimensional subspace of the populations and thus affects only about $N$ of the $N^2$ eigenvalues. We observe that sparse Lindblad operators are diagonally dominated, as coined in~\cite{Luitz2020}. This is illustrated in Fig.~\ref{fig:sparse_density}. The spectrum of $\hat{\cL}$ shows peaks at the positions of the peaks of its diagonal part, $-\frac{1}{2}\left(D\otimes\oper+\oper\otimes D\right)$, whose density is well described by the model~\eqref{eq:PdiagApprox}.

 On the other hand, at full rank, $R_{\cL}=N^2$,  the expression \eqref{eq:DiagonalBinomial} reduces to a single term, which is the Gaussian of variance $N^{-3}$. This is, in turn, the variance of the off-diagonal elements in $A$ at full rank. In this limit, which is also a dense limit, the sparsity mask in $A$ is trivial and $A + D$ form a GUE matrix. Similarly,  $\Phihat$ reduces to the elliptic matrix and the dense model~\eqref{eq:RMTmodelDense} of Section~\ref{Sec:face} is recovered.

The effective model for the sparse Lindbladian is significantly more complex than the fully dense case due to the presence of the mask, the deterministic component, and the diagonal dominance in $\Phidag(\oper)$. The transition to the dense model is by no means trivial. This is signaled by the fact that at $R_{\cL}=N^2$ the approximation in~\eqref{eq:PdiagApprox} breaks down, since $\sigma_{env}=0$, while the scale changes smoothly from $R_{\cL}^{-1/2}$ to $N^{-1}$. Instead, \eqref{eq:DiagonalBinomial} has to be used, which at $R_{\cL}=N^2$ ($r=1$) reduces to a single term on the scale $N^{-3/2}$ that combines with the off-diagonal model to the full GUE. The transition from \eqref{eq:PdiagApprox} to \eqref{eq:RMTmodelDense} occurs when $N^2-R_{\cL} \sim \mathcal O(N)$. %

Once the sparsity mask is fixed, the Lindbladian can be decomposed as a sum of a deterministic and a random term. In this model the deterministic components are $\Phihat^{M}$ and delta peaks that correspond to centers of the Gaussians in \eqref{eq:DiagonalBinomial}. The width of the Gaussians is smaller than the spacings between them, which justifies this decomposition. We remark that the decomposition into deterministic and random components is generic for random Lindbladians with a large number of sparse jump operators. In this model it is exhibited by the prominent Gaussian peaks on the dominating diagonal. The deterministic component $\Phihat^{M}$ of the model for $\Phihat$ is on a larger scale than the random one, but it affects only about $N$ of the $N^2$ eigenvalues, hence it does not stand out in the spectral density in this case. However, in some other models with sparse jump operators, the deterministic component is dominant and the random part provides a small correction, which results in a decomposition of the spectrum into disjoint islands~\cite{Luitz2020}.

For the Kolmogorov operators of the rank-preserving ensembles, the rates $S_{ij}=M_{ij}\sum_{\alpha=1}^{R_{\cL}}|X^\alpha_{ij}|^2$ are sums of $R_{\cL}$ independent terms.
Spectral properties of typical Kolmogorov operators can be captured by the following
random-matrix model,
\begin{equation}
    \cK \approx \frac{N}{R_{\cL}} M + \left(\frac{N}{R_{\cL}}\right)^{3/2} M\odot C_{\tau^2} - D .
    \label{eq:Kolmogorov_model}
\end{equation}
Here $M$ is the mask matrix identifying the pattern of non-zero elements in jump operators, $C_{\tau^2}$ is drawn from the real elliptic ensemble with the ellipticity parameter
 $\tau^2 = (1-b)^2$, normalized so that the variance of its elements is $1/N$. The model $D$ for the diagonal part is the same as for the diagonal part of $\Phidag(\oper)$ for Lindbladians.

\begin{figure*}[t]
\centering
\includegraphics[width=0.95\textwidth]{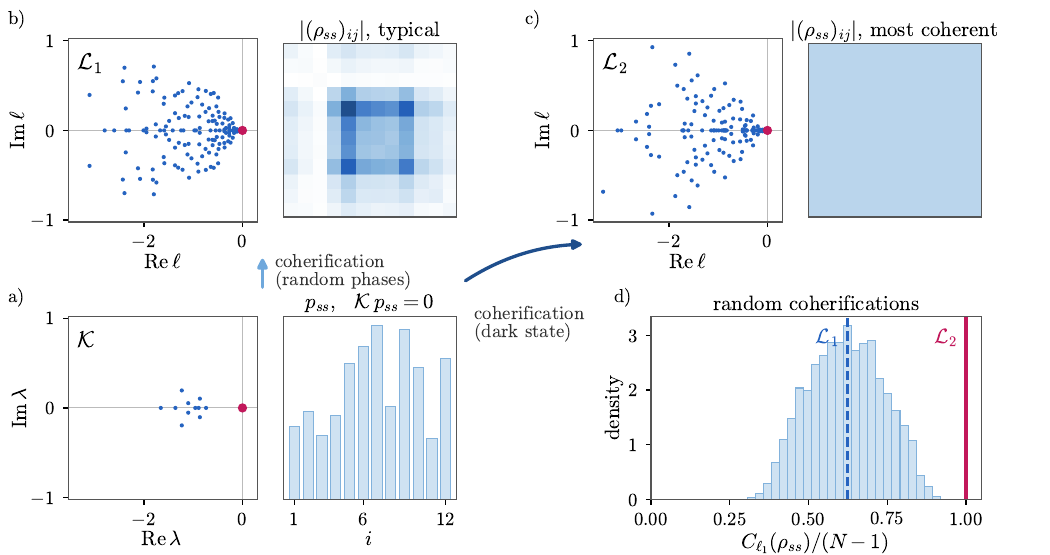}
\caption{\textbf{Coherification of a Kolmogorov operator.} a) Spectrum of a random Kolmogorov operator $\cK$ for $N=12$ and exponentially distributed rates, and its stationary state $p_{ss}$, $\cK p_{ss}=0$. b) A typical coherification, Eq.~\eqref{eq:coherification} with random phases, its spectrum and the absolute values of the entries of its stationary state $\rho_{ss}$, $\cL(\rho_{ss})=0$. c) The most coherent coherification, with the phases chosen so that the uniform superposition of all basis states, $\ket{\psi}=N^{-1/2}\sum_{i=1}^{N}\ket{i}$, is a dark state, and its pure and maximally coherent stationary state $\rho_{ss}=\ket{\psi}\bra{\psi}$, the projector on this dark state, with all entries $(\rho_{ss})_{ij}=1/N$. d) Distribution of the normalized $\ell_1$ coherence of $\rho_{ss}$ over $3000$ coherifications with random phases. The dashed and solid lines mark the operators of panels b) and c). Note that all Lindblad operators, when decohered, result in the same Kolmogorov operator $\cK$. %
}
\label{fig:stationary}
\end{figure*}

The mask matrix $M$ is the adjacency matrix of the Erd\H{o}s--R{\'e}nyi random graph. Therefore, for a wide range of sparsities its spectrum is well described by the Wigner semicircle on the scale $\sqrt{Ns(1-s)}$ with the
sparsity $s=R_{\cL}/N^2$ being the probability that two nodes are connected.
Taking into account the factor of $N/R_{\cL}$, the first term can be approximated by the GOE matrix on the scale $\sqrt{N/R_{\cL} - 1/N}$, which is also the scale of the diagonal  component $D$.
 The spectrum of the sparse elliptic component is on the scale of $\sqrt{N}/R_{\cL}$. This means that at intermediate sparsities the spectrum of the Kolmogorov operator is dominated by the deterministic symmetric mask and a diagonal real term. Since the only asymmetric component in the model above is subleading, almost all eigenvalues of $\cK$ are real, even at $b=1$. 
At intermediate sparsities, the spectrum of the Kolmogorov operator is centered at $-1$, spread on the scale $\sqrt{N/R_{\cL}-1/N}$, and described by the model
\begin{equation}
    \cK \approx -\oper + \sqrt{N/R_{\cL}-1/N} \left(H^{GOE} - {\cal A}_{G}\right),
\end{equation}
where ${\cal A}_G$, as in Eq.~\eqref{eq:Kolmogorov_dense}, is a diagonal matrix with independent standard Gaussian entries, which approximates the rescaled fluctuations of $D$ around $\oper$.

The above approximations cease to work as the Kolmogorov operator approaches its dense limit, which is indicated by the vanishing scale factor at $R_{\cL}=N^2$. When $N^2-R_{\cL} = O(N)$, the diagonal term reduces from a Gaussian mixture to a single Gaussian on the scale $N^{-3/2}$, where it pairs up with the elliptic term in \eqref{eq:Kolmogorov_model}. This transition is analogous to the one observed for Lindbladians. At the same scale, the mask matrix reduces its rank, resulting in the appearance of zero eigenmodes. In the fully dense limit the mask term takes the  form of the flat (van der Waerden) matrix $W$,
with all entries equal to $1/N$. 
It has $N-1$ zero eigenvalues and the Perron--Frobenius eigenvalue equal to $1$, which, after the shift by $-1$ from the diagonal term, corresponds to the zero eigenvalue of the Kolmogorov operator. Therefore, in the dense limit when describing the bulk of the spectrum, the mask term can be neglected and the RMT model reduces to Eq.~\eqref{eq:Kolmogorov_dense} with $\mu=1/N$ and $\sqrt{Nv}=N^{-3/2}$. Here $\tau^2=(1-b)^2$. The transition in the mask matrix falls into the class of percolation transitions, as the matrix $J-M$, with $J$ the all-ones matrix, can be interpreted as the adjacency matrix of the Erd\H{o}s--R{\'e}nyi graph~\cite{ErdosRenyi1,ErdosRenyi2}. In the regime when the average connectivity is of order unity, it undergoes a percolation transition.
In contrast to the generic classical ensemble~\eqref{eq:classical_generic}, whose rates fluctuate on the scale of their mean, the rates here are self-averaging. This is why the symmetric mask dominates and almost all eigenvalues are real even at $b=1$.

\subsection{Evolution of the spectra along the classical-quantum transition}
\label{sec:alongTransition}

We saw that in the classical regime, the Kolmogorov operator requires rescaling by $N^{-3/2}$, while the generic Lindbladian requires rescaling by $qN^{-1}$. To capture the transition to the classical regime, we parameterize $q = \kappa N^{-1/2}$.
Here the Kolmogorov scale $N^{-3/2}$ refers to the self-averaging rates of Eq.~\eqref{eq:Kolmogorov_dense}, that is, to the vertical line starting at $(1,b,1)$.

To describe the spectral density at this transition, we perform the rescaling $\cL =-\oper +N^{-3/2} \cL'$ and we model $\cL'$ as an additive combination of the RMT models for both regimes
\begin{equation}
    \cL' \sim \cL^{cl} + \kappa \cL_{bulk}.
\end{equation}
The Kolmogorov block for the classical Lindbladian has been analyzed in Section~\ref{sec:classical}. To complete the picture we use Eq.~\eqref{eq:dkl}. In the dense case the column sums of $S$ are $1+N^{-3/2}g_k$ with approximately standard Gaussian $g_k$, hence $d_{kl}\approx -1-N^{-3/2}(g_k+g_l)/2$. In the rescaled units, $\cD$ is thus a diagonal matrix with Gaussian elements of zero mean and variance $1/2$. Its elements are correlated, as $d_{kl}$ and $d_{km}$ share $g_k$, and they are correlated with the diagonal of $\cK$, but for large $N$ these correlations can be neglected in modeling the macroscopic eigenvalue density. Since $\cD\oplus\cD$ carries $N(N-1)$ of the $N^2$ eigenvalues, the spectrum of the full Lindbladian at $q=0$ is dominated by the real decay rates of the coherences, while the spindle of $\cK$ carries only a fraction $1/N$ of the eigenvalues.

Coherification~\cite{KCPZ18} selects a preimage under superdecoherence, which in general is not unique. For quantum states, a coherification of a probability vector $p$ is any density matrix $\rho$ with the diagonal $\rho_{ii}=p_i$, and for quantum channels it is any channel which decoheres to a given classical stochastic matrix~\cite{KCPZ18}. For Markov generators we define a coherification of a Kolmogorov operator $\cK$ as any Lindblad operator $\cL$ which decoheres to it, that is, whose Kossakowski matrix has the diagonal entries $K_{ij,ij}=S_{ij}$ fixed by the rates of $\cK$. Superdecoherence erases the off-diagonal entries of $K$, and coherification restores them under the single constraint that $K$ stays positive. A given $\cK$ therefore has many coherifications, and choosing one of them at random turns $\cK$ into an ensemble of Lindblad operators, in the spirit of the generation of random quantum channels~\cite{KNPPZ21}.

The simplest coherifications are obtained with random phases. A single jump operator
\begin{equation}
L=\sum_{i,j}\sqrt{S_{ij}}\,e^{i\varphi_{ij}}E_{ij},
\label{eq:coherification}
\end{equation}
with arbitrary phases $\varphi_{ij}$ decoheres to $\cK$ for any choice of the pure-dephasing rates $S_{jj}$, and its Kossakowski rank is $R_{\cL}=1$, much smaller than $R_{\cK}$. More generally, the rates can be distributed among several jump operators, $L_\alpha=\sum_{i,j}\sqrt{w^{\alpha}_{ij}S_{ij}}\,e^{i\varphi^{\alpha}_{ij}}E_{ij}$ with $w^{\alpha}_{ij}\ge 0$ and $\sum_\alpha w^{\alpha}_{ij}=1$, and every such set again decoheres to $\cK$. The classical dynamics leads from $\cK$ to its asymptotic probability vector $p_{ss}$, $\cK p_{ss}=0$, while each coherification leads to a Lindblad operator with its own asymptotic density matrix $\rho_{ss}$, $\cL(\rho_{ss})=0$.

Different coherifications of the same $\cK$ are not equivalent. They have different spectra and, most importantly, different asymptotic states $\rho_{ss}$, see Fig.~\ref{fig:stationary}. Some of them stand out because their asymptotic states are much more coherent than the others, with many strong off-diagonal elements, so that for them the quantum effects are most prominent. We quantify this by the $\ell_1$ coherence $C_{\ell_1}(\rho_{ss})=\sum_{i\neq j}|(\rho_{ss})_{ij}|$, which ranges from $0$ for a diagonal state to $N-1$ for a pure state with equal moduli of all its entries. For random phases the coherence is broadly distributed, see Fig.~\ref{fig:stationary}(d).

Specific coherifications reach the ends of this distribution. At the upper end, if the phases in Eq.~\eqref{eq:coherification} are chosen such that $\sum_j\sqrt{S_{ij}}\,e^{i\varphi_{ij}}=0$ for every $i$, which is possible whenever in each row the largest amplitude $\sqrt{S_{ij}}$ does not exceed the sum of the others, then $L|\psi\rangle=0$ for $|\psi\rangle=N^{-1/2}\sum_j|j\rangle$. The projector on the dark state is the steady state, $\cL(|\psi\rangle\langle\psi|)=0$, and it is pure and maximally coherent, $C_{\ell_1}=N-1$, see Fig.~\ref{fig:stationary}(c). Its populations are uniform, equal to $1/N$, even though the classical stationary state $p_{ss}$ is in general not. At the lower end, suppose that a coherification has a stationary state which is diagonal in the basis $\{|j\rangle\}$, $\rho_{ss}=\sum_i \pi_i E_{ii}$. Then the diagonal entries of $\cL(\rho_{ss})$ read
\begin{equation}
\left[\cL(\rho_{ss})\right]_{ii}=\sum_{j} S_{ij}\pi_j-\pi_i\sum_{k}S_{ki}=(\cK\pi)_i ,
\label{eq:stationary_decohered}
\end{equation}
where a Hamiltonian part does not contribute, as its commutator with a diagonal matrix has a vanishing diagonal. Hence $\cK\pi=0$, and an incoherent stationary state of any coherification coincides with the classical one, $\pi=p_{ss}$, whenever $\cK$ is irreducible. The populations of $\rho_{ss}$ can thus deviate from $p_{ss}$ only through the coherences generated by coherification. A stronger coherence does not imply a larger deviation, however. The populations of the maximally coherent state are uniform, so they deviate from $p_{ss}$ only as much as $p_{ss}$ itself deviates from the uniform distribution, and for symmetric rates, $S_{ij}=S_{ji}$, they coincide with $p_{ss}$.

So far $\cK$ was dense. For the rank-preserving ensembles the rates vanish outside the mask, so the coherified jump operators keep the sparsity of the mask, and for $b>0$ this sparsity can lead to a localization of both asymptotic states. When each column of $\cK$ contains only a few non-zero rates, and these rates fluctuate on the scale of their mean, the probability flow into some states is much stronger than into others, and $p_{ss}$ concentrates on fewer states. At $b=0$ the rates are symmetric, and $p_{ss}$ remains uniform for any sparsity, as long as $\cK$ is irreducible. %

\section{Cube of channels}
\label{MapCube}

In this section we construct a three-parameter family of random quantum channels.
Consider first a linear map $\Psi$ sending  the set $\Omega_N$ of mixed states into itself.
Making use of the  Choi--Jamio{\l}kowski isomorphism  \cite{Cho75,Jam}
such a  quantum map can be represented by its dynamical (Choi) matrix,
\begin{equation}
J_{\Psi} := (\Psi \otimes {\oper_N}) |\tilde\psi^+\rangle \langle \tilde\psi^+|,
\label{C--J}
\end{equation}
where $|\tilde\psi^+\rangle=\sum_{i=1}^N |i,i\rangle=\sqrt{N}\,|\psi^+\rangle$ is the unnormalized vector and $|\psi^+\rangle$
denotes the maximally entangled state of the $N \times N$ system described
in the composite Hilbert space, ${\cal H}_A  \otimes {\cal H}_B$.
For any completely positive map $\Psi$ the Choi matrix of order $N^2$ is positive, $J_{\Psi}\ge 0$,
while the partial trace condition, ${\rm Tr}_A J_{\Psi}={\oper}_N$,
implies that the map $\Psi$  preserves the trace and forms a quantum channel
also called a quantum operation. Both matrices
are related by the reshuffling transformation, denoted by the superscript $\sharp$, $\Psi=J^{\sharp}$,
where in a four-index notation reshuffling reads \cite{BZ17},
$J_{ij,kl}^{\sharp}=J_{ik,jl}$.

Eigenvectors of the matrix $J$ of size $N^2$ reshaped into
square matrices of size $N$ determine Kraus operators $A_i$,
which allow one to represent the map  \cite{BZ17},
\begin{equation}
\label{operation_decompos}
     \Psi = \sum_{j=1}^R A_j \otimes {\overline A_j}.
\end{equation}
If the Kraus rank $R$ of the map $\Psi$, 
defined as the rank of the corresponding Choi matrix $J$,  
is equal to one, the single Kraus operator is unitary, 
$AA^{\dagger} = {\oper}$, due to the trace-preserving condition.
The above form  (\ref{operation_decompos})
shows that the superoperator satisfies the property,
 $\overline{\Psi}=\Psi^F$, where the flip transformation 
 exchanges both subsystems,  $X_{ij,kl}^F=X_{ji,lk}$.
This relation is equivalent to the fact that
the Choi matrix $J$ is Hermitian, $J=J^{\dagger}$.

Therefore, if $J$ is real it has to be symmetric, $J=J^T$,
so all Kraus operators become real, $A_i=\overline{A}_i$.
This condition implies that  the superoperator
satisfies the flip symmetry, $\Psi=\Psi^F$, which can be rewritten
with the help of the SWAP operator, ${\cal S}|i,j\rangle=|j,i\rangle$, 
\begin{equation}
\label{psi_SWAP}
     \Psi {\cal S} =   {\cal S} \Psi.
\end{equation}
Note that the basis-dependent SWAP symmetry of a quantum map discussed in this work
differs from the detailed balance symmetry analyzed by Crooks \cite{Crooks08}. 
 However, this symmetry is related
to an assumption concerning the Lindblad
 operators determined 
 by real Kossakowski matrices $K$.

\begin{figure}[t]
\centering
\includegraphics[width=\columnwidth]{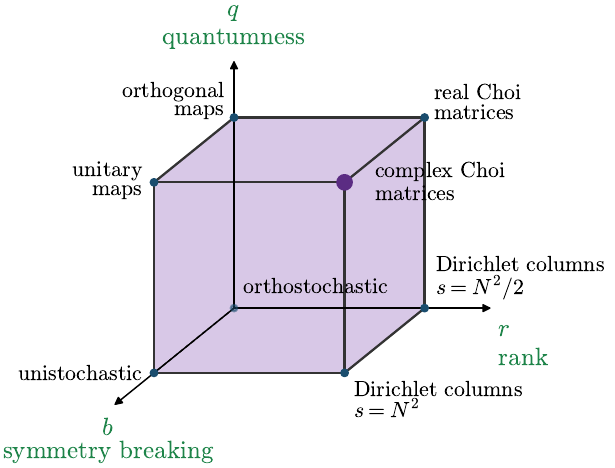}
\caption{\textbf{Cube of random channels.} The three axes correspond to the relative rank $r=(R-1)/(N^2-1)$ of the Choi matrix $J$, the parameter $b$ describing breaking of the SWAP symmetry~\eqref{psi_SWAP}, which at $b=0$ makes all Kraus operators $A_i$ real, and the quantumness parameter $q$, with quantum channels at $q=1$ (top face) and classical stochastic matrices at $q=0$ (bottom face). The vertices are labeled by the ensembles described in the text.}
\label{fig:operation_cubeA}
\end{figure}

This symmetry has a simple physical meaning. In the vectorized form the SWAP operator acts as transposition, ${\cal S}\,{\rm vec}(\rho)={\rm vec}(\rho^T)$, so Eq.~\eqref{psi_SWAP} is equivalent to $\Psi(\rho^T)=\Psi(\rho)^T$. For a Hermitian $\rho$ one has $\rho^T=\overline\rho$, so its symmetric and antisymmetric parts are ${\rm Re}\,\rho$ and $i\,{\rm Im}\,\rho$. A map with real Kraus operators thus evolves them independently, sends real states to real states, and has a real stationary state whenever the latter is unique. Its superoperator splits into two independent real blocks acting on the symmetric and antisymmetric subspaces, of dimensions $N(N+1)/2$ and $N(N-1)/2$, so the eigenvalues belonging to different blocks do not repel each other.

To define an ensemble of random quantum channels \cite{BCSZ09,CN10,SRCT20,KNPPZ21}
it is convenient to take complex rectangular random Ginibre matrices $G_R$
of size $N^2 \times R$ with fixed $R\le N^2$. Then the Wishart structure, $W=G_R G_R^{\dagger}$,
yields a positive matrix $W$ of order $N^2$ and typically of rank $R$.
Let $Z={\rm Tr}_A W$ denote the partial trace,
also positive by construction and typically non-singular. 
Thus the square root $\sqrt{Z}$ is well defined and  can be inverted.
Following \cite{BCSZ09} we apply it to
 transform the random Wishart matrix $W$ into a Choi matrix of a quantum operation,
\begin{equation}
\label{cube-operations2}
J =  \Bigl( {\oper}_N \otimes \frac{1}{\sqrt{Z}} \Bigr)
W \Bigl( {\oper}_N \otimes \frac{1}{\sqrt{Z}} \Bigr).                           
\end{equation}
The ranks of $W$ and of the Choi matrix $J$ are generically the same and equal to $R$. Indeed, Eq.~\eqref{cube-operations2} is a Hermitian congruence with the invertible matrix ${\oper}_N\otimes Z^{-1/2}$, and a Hermitian congruence with an invertible matrix does not change the rank~\cite{HornJohnson2013}. The Kraus rank of the resulting channel, equal to the rank of $J$, is therefore $R$. %

This allows us to introduce the  rescaled Kraus rank,
 $r=(R-1)/(N^2-1) \in [0,1]$, labeling an ensemble.
In general, the initial matrix $G_R$, used to create the Wishart matrix $W$,
can be taken as $G_R=X+i\,bY$, where $X$ and $Y$ are independent real Ginibre matrices
of size $N^2\times R$ and $b\in[0,1]$.
In such a way  one obtains a two-parameter family of quantum operations
which  forms the upper, quantum face of the cube of quantum channels, $\Psi(r,b,q=1)$.
Note that the parameter $b$, which characterizes a Choi matrix $J_{\Psi}$ 
and the corresponding operation $\Psi$, describes breaking of the flip symmetry~\eqref{psi_SWAP} of the map.

To move inside the cube, we use superdecoherence of quantum channels~\cite{KCPZ18,KNPPZ21},
 and introduce a quantumness parameter, $0\le q \le 1$, 
 which governs the transition from quantum,  at $q=1$, to classical, $q=0$, channels.
Such a transition is realized by diminishing  all off-diagonal entries of the Choi matrix,
 $J_{ij} \to q J_{ij}$ for any $i\ne j$.
However, this step typically changes the rank of the dynamical matrix,
hence such a procedure for $q$ gradually decreased from $1$ to $0$  
does not keep the parameter $r$ fixed
and does not correspond to vertical lines pointing down the cube, as in the case of generators.

We follow the idea presented in Section~\ref{sec:mask} and introduce the masking matrix $M$,  which determines the subspace of size $R$
in which decoherence takes place. In contrast to the case of generators, the mask alone does not keep the rank fixed, as the normalization~\eqref{cube-operations2}
can fill the diagonal entries of $J$ left empty by the mask, and the rank then grows for $q<1$.
Therefore, the rank parameter $r$ refers to the Choi matrix at the upper face, $q=1$. With this convention $r$
is kept fixed for any $q>0$, while a discontinuity may occur
only at $q=0$, where the Choi matrix becomes diagonal and its rank equals the number of non-zero entries of the classical stochastic matrix $T$. This number can still be as large as $N^2$, whereas the matrix rank of $T$ cannot exceed $N$.
To satisfy the partial trace condition, ${\rm Tr}_A J_{\Psi}={\oper}_N$,
  one has to assume that the rank $R\ge N$, so the matrix $M$ of size $N^2$ has at least $N$ non-zero elements.
  Thus in this case the parameter $r\ge r_{\rm min}=1/(N+1)$,
  so the set of allowed parameters forms an exact cube only asymptotically,
  for $N\to \infty$.
  
A sketch of the cube of quantum channels is presented in Fig.~\ref{fig:operation_cubeA}. Let us now discuss the corners of the cube.

\medskip

\noindent
A) Upper, {\sl quantum} face of the cube of quantum channels, $\Psi(r,b,1)$.

\begin{itemize}[leftmargin=4ex,labelwidth=3ex,labelsep=1ex,align=left]

\item[\vtx{1}{1}{1}] \textit{Vertex $(1,1,1)$}. This is the standard ensemble of random operations of full rank and complex Choi matrices~\cite{BCSZ09}, which covers uniformly the set of quantum maps~\cite{KNPPZ21}. The spectrum consists of the leading Perron--Frobenius eigenvalue $\lambda_1=1$ and the bulk of eigenvalues approximated by the real Ginibre ensemble, which covers the rescaled Girko disk~\cite{Gi84} of radius $\varrho=1/N$. Asymptotically the distribution of eigenvalues becomes uniform in the disk, while the spectral gap, $\gamma=1-1/N$, converges to unity.

\item[\vtx{0}{1}{1}] \textit{Vertex $(0,1,1)$}. Quantum operations of rank one are random unitary transformations, $\rho'=U\rho U^{\dagger}$, with unitaries distributed according to the Haar measure on $U(N)$~\cite{NC10}. The entire spectrum of the superoperator $\Psi=U\otimes {\overline U}$ is located on the unit circle.

\item[\vtx{1}{0}{1}] \textit{Vertex $(1,0,1)$}. Quantum stochastic maps of full rank, $R=N^2$, with real Choi matrices. The SWAP symmetry condition~\eqref{psi_SWAP} implies that all Kraus operators $A_j$ are real.

\item[\vtx{0}{0}{1}] \textit{Vertex $(0,0,1)$}. Rank-one maps satisfying the symmetry condition~\eqref{psi_SWAP} correspond to Haar random orthogonal transformations, $\rho'=O\rho O^T$ with $O O^T={\oper}_N$.

\end{itemize}

It is necessary to emphasize that in the classical limit, $q \to 0$,
 sudden changes of the rescaled rank $r$ may occur.
For any $q >0$ we discuss the rank $R$ of the Choi 
matrix, $J=\Psi^{\sharp}$, 
which in the generic case reads  $R_{\rm max}=N^2$.
In the classical case,  $q=0$,
the dynamics of the system is described by a stochastic matrix $T$ of order $N$.
Note that in this case the rank of the Choi matrix is equal to the
number of non-zero entries of $T$, which is typically different from its matrix rank.
Furthermore, in the classical case, $q=0$,
the symmetry-breaking parameter $b$ becomes less relevant,
as it characterizes different probability measures
in the same set of classical stochastic matrices. To describe the
joint probability distribution 
defining a normalized probability vector
$p$ of size $N$
or a column of a stochastic matrix
it is convenient to introduce the 
{\sl Dirichlet distribution}

\begin{equation}
\label{Diri}
D_s(p_1,\dots,p_N) = C_N \, \delta
\Bigl( 1 - \sum_i p_i\Bigr) \prod_{i=1}^N
p_i^{s-1},     \end{equation}
where $C_N=\Gamma(Ns)/\Gamma(s)^N$ is the normalization constant.
Note that in the particular 
case, $s=1$, one obtains the
flat distribution
covering the probability simplex
uniformly.

The Dirichlet distribution has a simple origin. Superdecoherence maps a channel onto the stochastic matrix $T$ formed by the diagonal entries of its Choi matrix, $T_{ij}=J_{ij,ij}$. For the Wishart construction~\eqref{cube-operations2} the corresponding diagonal entries of $W=G_RG_R^{\dagger}$ are sums of $R$ squared moduli of independent Gaussian variables. They are thus distributed according to the Gamma distribution with the shape parameter $R$ for complex $G_R$, $b=1$, and $R/2$ for real $G_R$, $b=0$. After the normalization by $Z$ in Eq.~\eqref{cube-operations2}, each column of $T$ is distributed exactly according to the Dirichlet distribution~\eqref{Diri} with $s=R$ for complex $G_R$~\cite{KNPPZ21} and $s=R/2$ for real $G_R$, for any rank $R$. Indeed, the $R$ Kraus operators stacked on top of each other form a Haar random isometry of size $NR\times N$. Each of its columns is distributed uniformly on the complex (real) unit sphere, and the entries of the corresponding column of $T$ are sums of $R$ squared moduli of its components. Different columns of $T$ are not independent, as the columns of the isometry are orthogonal. For $R=1$ the isometry is a Haar random unitary (orthogonal) matrix. The columns of unistochastic and orthostochastic matrices therefore follow the Dirichlet distribution with $s=1$ and $s=1/2$, respectively. Hence the Dirichlet parameter grows along the bottom edges of the cube, from $s=1$ to $s=N^2$ at $b=1$ and from $s=1/2$ to $s=N^2/2$ at $b=0$.

\medskip

\noindent
B) Lower, {\sl classical} face of the cube of quantum channels, $\Psi(r,b,0)$, describes various ensembles of random stochastic matrices of order $N$.

\begin{itemize}[leftmargin=4ex,labelwidth=3ex,labelsep=1ex,align=left]

\item[\vtx{1}{1}{0}] \textit{Vertex $(1,1,0)$}. Random stochastic matrices generated by superdecoherence of random quantum channels contain columns distributed according to the Dirichlet distribution~\eqref{Diri} with $s=N^2$. The radius $\varrho$ of the essential spectrum, that is, the size of the rescaled Girko disk in the complex plane, behaves as $N^{-3/2}$~\cite{KNPPZ21}. Note that this ensemble {\sl does not} cover the set of stochastic matrices in a uniform way. For the flat measure, $s=1$, the radius $\varrho$ of the Girko disk behaves as $N^{-1/2}$~\cite{Ho09,Cha10}.

\item[\vtx{0}{1}{0}] \textit{Vertex $(0,1,0)$}. Random unistochastic matrices are generated from Haar unitaries by the Hadamard product, $T=U\odot{\overline U}$, so that $T_{ij}=|U_{ij}|^2$. Their spectra belong to a set inside the unit circle~\cite{ZKSS03}, which contains all regular $k$-gons, $k=2,\dots,N$, and is limited by the bounds obtained for bistochastic matrices~\cite{HJL22}, in general a subset of the Karpelevich region~\cite{Ka51,Dj90,CDTZ26} describing the spectra of stochastic matrices.

\item[\vtx{1}{0}{0}] \textit{Vertex $(1,0,0)$}. Random stochastic matrices generated by superdecoherence of quantum maps with SWAP symmetry have columns distributed according to the Dirichlet distribution with $s=N^2/2$.

\item[\vtx{0}{0}{0}] \textit{Vertex $(0,0,0)$}. Random orthostochastic matrices, $T_{ij}=O_{ij}^2$, have their spectra in the unit disk~\cite{ZKSS03}.

\end{itemize}

Superdecoherence of random quantum channels and the transition to random stochastic matrices along the edge $(1,1,q)$ of the cube were analyzed in Ref.~\cite{KNPPZ21}, where it was shown that the effective scaling parameter behaves as $\beta=q\sqrt{N}$, so the transition is practically completed at $q_c\approx 1/\sqrt{N}$.

\section{Cube of states}
\label{App:stateCube}

The set $\Omega_N$ of quantum states (normalized density matrices)  forms a compact, convex set in ${\mathbbm R}^{N^2-1}$. Ensembles of random quantum states generated according to the flat, Hilbert--Schmidt measure in this set were analyzed in Refs.~\cite{SZ04,ZPNC11}. In this section we propose a three-parameter family of ensembles of random quantum states which forms a cube and allows one to interpolate between pure and mixed states, real and complex states, and quantum and classical states.

In this case the symmetry-breaking parameter $b$ describes the transition from generic complex density matrices to real ones. Such real density matrices, called {\sl rebits} for $N=2$~\cite{CFR01}, are often studied in the context of quantum entanglement and information processing~\cite{BPCP03,DGBR15}, as they simplify the problem studied. Furthermore, the role played by the imaginary part of density matrices in standard quantum theory is a recurrently discussed topic; see, e.g., Ref.~\cite{HG18}.

To demonstrate a link with the Lindblad equation~\eqref{eq:Lindblad_jump}, consider GKLS evolution for which the maximally mixed state $\sigma=\oper/N$ is invariant. Representing the corresponding Kossakowski matrix $K$ in a basis consisting of Hermitian operators, one finds that it becomes real symmetric, $K={\overline K}$, when the dynamics satisfies the detailed balance condition~\cite{DetailedBalance2023}. Hence, decreasing the imaginary part of $K$, which can be treated as an auxiliary quantum state of size $N^2$, corresponds to imposing the detailed balance.

\begin{figure}[t]
\centering
\includegraphics[width=\columnwidth]{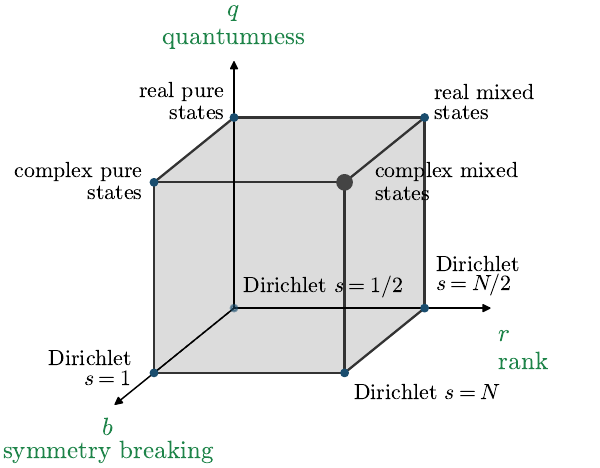}
\caption{\textbf{Cube of random states.} The three axes correspond to the scaled rank of the density matrix, $r=(R-1)/(N-1)$, the parameter $b$ describing breaking of the conjugation symmetry, $\rho={\overline\rho}$, and the quantumness parameter $q$, with the set $\Omega_N$ of quantum density matrices at $q=1$ (top face) and classical probability vectors at $q=0$ (bottom face). At the bottom face the probability vectors are distributed according to the Dirichlet distribution $D_s$, Eq.~\eqref{Diri}, with the parameter $s$ indicated at each vertex.}
\label{fig:states_cube}
\end{figure}

Let $G_R=X+i\,bY$, where $X$ and $Y$ are independent real Ginibre matrices of size $N\times R$ with $R=1,\dots,N$ and $b\in[0,1]$. The Wishart product $G_RG_R^{\dagger}$ is a positive matrix of rank $R$, and we define random density matrices
\begin{equation}
\label{cube-states1}
\rho_{r,b}=\frac{G_RG_R^{\dagger}}{{\rm Tr}\,G_RG_R^{\dagger}},\qquad r=\frac{R-1}{N-1}.
\end{equation}
For $b=1$ the matrix $G_R$ belongs to the complex Ginibre ensemble, and for $R=N$ one obtains the ensemble of generic complex random states which covers the entire set $\Omega_N$ uniformly~\cite{SZ04}. For $b=0$ the matrix $G_R$ is real and one arrives at real random states, $\rho={\overline\rho}$. To describe decoherence and mimic the quantum-to-classical transition we introduce the quantumness parameter $q\in[0,1]$ and write
\begin{equation}
\label{cube-states2}
\rho_{r,b,q}=q\,\rho_{r,b}+(1-q)\,{\rm diag}(\rho_{r,b}).
\end{equation}
For a large dimension $N$ this family of ensembles, labeled by the vector $(r,b,q)$, forms a cube, shown in Fig.~\ref{fig:states_cube}. The first axis controls the rank of the density matrix and describes the transition between pure and mixed states. The second one represents the transition between real and complex density matrices, related to breaking of the conjugation symmetry, while the third one describes decoherence and the transition from quantum to classical states. As in the case of quantum channels, the decoherence~\eqref{cube-states2} makes the density matrix generically of full rank for any $q<1$, so the rank parameter $r$ refers to the quantum state $\rho_{r,b}$ at the upper face.

The classical face is described by the Dirichlet distribution~\eqref{Diri}. The diagonal entries of $G_RG_R^{\dagger}$ are sums of $R$ squared moduli of independent Gaussian variables. For $b=1$ they are distributed according to the Gamma distribution with the shape parameter $R$, and for $b=0$ with the shape parameter $R/2$. Since the normalization in Eq.~\eqref{cube-states1} is the sum of these diagonal entries, the probability vector $p={\rm diag}(\rho_{r,b})$ obtained by complete decoherence follows exactly the Dirichlet distribution with $s=R$ for complex states and $s=R/2$ for real states.

Eight vertices of the $(r,b,q)$ cube correspond to the following ensembles.

\medskip

\noindent
A) Upper, {\sl quantum} face of the cube of quantum states, $(r,b,1)$.

\begin{itemize}[leftmargin=4ex,labelwidth=3ex,labelsep=1ex,align=left]

\item[\vtx{1}{1}{1}] \textit{Vertex $(1,1,1)$}. This is the standard ensemble of complex mixed quantum states of full rank, which covers uniformly the set $\Omega_N$ of density matrices~\cite{SZ04,ZPNC11}. The spectral density $P(\lambda)$ displays $N$ oscillations and asymptotically converges to the Marchenko--Pastur distribution $MP_1(\lambda)$, where $\lambda$ denotes an eigenvalue of $\rho$ multiplied by the dimension $N$. The average von Neumann entropy of $\rho$ behaves as $\langle S^{\rm mix}\rangle\approx\log N-1/2$~\cite{ZPNC11}. Such states can be obtained by partial trace of random pure states of size $N^2$.

\item[\vtx{0}{1}{1}] \textit{Vertex $(0,1,1)$}. Random quantum states of rank $R=1$ form the unique, unitarily invariant ensemble of random pure states, $\rho_{\psi}=|\psi\rangle\langle\psi|$, induced by the Haar measure on $U(N)$. It covers uniformly the complex projective manifold ${\mathbbm C}P^{N-1}$ of real dimension $2(N-1)$~\cite{BZ17}. For any pure state the entropy vanishes, $S^{\rm pure}=0$.

\item[\vtx{1}{0}{1}] \textit{Vertex $(1,0,1)$}. Random real quantum states of full rank cover the subset $\Omega_N^{\rm Re}$ of real states, of dimension $N(N+1)/2-1$.

\item[\vtx{0}{0}{1}] \textit{Vertex $(0,0,1)$}. Random real pure states live in the real projective manifold ${\mathbbm R}P^{N-1}$, with the measure induced by the Haar measure on the orthogonal group $O(N)$.

\end{itemize}

\noindent
B) Lower, {\sl classical} face of the cube, $(r,b,0)$, describes probability vectors $p$ of order $N$ distributed according to the Dirichlet distribution~\eqref{Diri} with the parameter $s$.

\begin{itemize}[leftmargin=4ex,labelwidth=3ex,labelsep=1ex,align=left]

\item[\vtx{1}{1}{0}] \textit{Vertex $(1,1,0)$}. Classical states generated by decoherence of complex random quantum states of full rank are distributed according to the Dirichlet distribution $D_s(p)$ with $s=N$~\cite{KNPPZ21}. For large $N$ the distribution is strongly concentrated at the uniform vector $p_*=(1/N,\dots,1/N)$.

\item[\vtx{0}{1}{0}] \textit{Vertex $(0,1,0)$}. Classical states obtained by decoherence of complex random pure states, $p={\rm diag}(\rho_{\psi})$, are distributed according to the uniform measure on the simplex, that is, the Dirichlet distribution with $s=1$. The average Shannon entropy of the vector $p$ behaves as $\langle S^{\rm pure}_{\rm dec}\rangle\approx\log N-(1-\gamma)$~\cite{BZ17}, where $\gamma\approx 0.577$ is the Euler constant. It is equal to the average entropy of the squared moduli of a column of a random unitary matrix $U$ of order $N$.

\item[\vtx{1}{0}{0}] \textit{Vertex $(1,0,0)$}. Classical states obtained by decoherence of random real states of full rank are described by the Dirichlet distribution with $s=N/2$. For large $N$ the distribution is again strongly concentrated at the uniform probability vector.

\item[\vtx{0}{0}{0}] \textit{Vertex $(0,0,0)$}. Classical states obtained by decoherence of random real pure states cover the probability simplex according to the Dirichlet distribution with $s=1/2$, as follows from the argument given above for real states, $s=R/2$, with $R=1$. Their average entropy is equal to the average entropy of the squared moduli of a column of a random orthogonal matrix $O$ of order $N$.

\end{itemize}

\section{Possible generalizations of the $M$-cube}
\label{Generalizations}

The symmetry-breaking axis $b$ of the $M$-cube measures the degree of violation of detailed balance. Throughout this work detailed balance was defined with respect to the maximally mixed state, $\sigma=\oper/N$, for which the condition reduces to the reality of the Kossakowski matrix written in a basis of Hermitian operators~\cite{DetailedBalance2023}. Quantum detailed balance can, however, be defined with respect to \textit{any} full-rank state $\sigma$~\cite{Alicki-DB,Davies1,DetailedBalance2023}. Let $\cL^{*}$ denote the dual Lindblad operator acting on observables, ${\rm Tr}\,[X\cL(\rho)]={\rm Tr}\,[\cL^{*}(X)\rho]$. A Lindblad operator satisfies quantum detailed balance with respect to $\sigma$ if $\cL^{*}$ is self-adjoint with respect to a scalar product weighted by $\sigma$,
\begin{equation}
\langle X,\cL^{*}(Y)\rangle_{\sigma}=\langle \cL^{*}(X),Y\rangle_{\sigma}
\label{eq:DBsigma}
\end{equation}
for all operators $X,Y$, where $\langle X,Y\rangle_{\sigma}={\rm Tr}\left(\sigma^{1-s}X^{\dagger}\sigma^{s}Y\right)$. This is a scalar product only if $\sigma$ has full rank, $\sigma>0$, as otherwise $\langle X,X\rangle_{\sigma}=0$ for some $X\neq 0$. The choice $s=0$ gives the GNS form of Alicki~\cite{Alicki-DB}, and $s=1/2$ gives the KMS form~\cite{CM17}. Setting $X=\oper$ and using $\cL^{*}(\oper)=0$ one finds ${\rm Tr}[\sigma\cL^{*}(Y)]=0$ for all $Y$, so $\cL(\sigma)=0$ and $\sigma$ is a stationary state. For $\sigma=\oper/N$ both forms reduce to $\langle X,Y\rangle_{\sigma}={\rm Tr}(X^{\dagger}Y)/N$, and Eq.~\eqref{eq:DBsigma} becomes the self-adjointness of $\cL$ with respect to the Hilbert--Schmidt product, which is equivalent to the reality of the Kossakowski matrix used throughout this work~\cite{DetailedBalance2023}. The classical counterpart is the familiar condition $\cK_{ij}\pi_j=\cK_{ji}\pi_i$ with respect to a probability vector $\pi$, which is the diagonal of $\sigma$.

While the parameter $b$ labels the ensemble, a quantitative definition of the degree of violation of detailed balance for an individual generator and with respect to an arbitrary full-rank state $\sigma$ remains an open problem. Such a measure should vanish exactly under detailed balance, be independent of the choice of jump operators, and reduce to $b$ for the ensembles considered here. 

\begin{figure}[t]
\centering
\includegraphics[width=0.95\columnwidth]{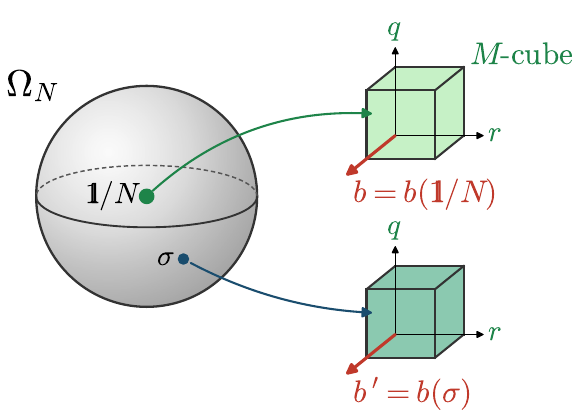}
\caption{\textbf{Detailed balance can be defined with respect to any full-rank state $\sigma$.} Each interior point of the set $\Omega_N$ of states of dimension $N$, sketched as a generalized Bloch ball, can serve as the reference state $\sigma$. The axis $b\in[0,1]$, describing the degree of detailed balance violation, depends on this choice, $b=b(\sigma)$, so that a cube of Markov generators is attached to every full-rank state $\sigma$. This results in a fibration over the interior of $\Omega_N$. The $M$-cube corresponds to the maximally mixed state, $\oper/N$, at the center of $\Omega_N$. 
}
\label{fig:fibration}
\end{figure}

The parameter $b$ thus acquires a second label, the reference state $\sigma$ with respect to which the symmetry and its breaking are defined, $b=b(\sigma)$. The family of generators becomes a \textit{fibration}~\cite{Husemoller1994} over the interior of the set $\Omega_N$ of states of dimension $N$, sketched in Fig.~\ref{fig:fibration} as a generalized Bloch ball. To each full-rank reference state $\sigma\in\Omega_N$ we attach a whole cube of Markov generators, whose symmetry-breaking axis measures the violation of detailed balance with respect to $\sigma$. The $M$-cube studied above is the fiber over the maximally mixed state $\sigma=\oper/N$ at the center of $\Omega_N$, which lies both on the quantum and on the classical face of the cube of states (Section~\ref{App:stateCube}). Any other mixed state of full rank defines its own cube. For the states on the boundary of $\Omega_N$, including the pure ones, the product weighted by $\sigma$ is no longer a scalar product, and the parameter $b$ is not defined. Choosing $\sigma$ at random from the ensembles of full-rank states of Section~\ref{App:stateCube}, real or complex, quantum or classical, leads to new ensembles of random Lindblad and Kolmogorov operators with a prescribed stationary state.

Detailed balance is one particular symmetry, and the axis $b$ can be replaced by the degree of violation of any other symmetry of Markov generators. The symmetry classification of Lindbladians, which extends the tenfold way of closed systems, was recently developed~\cite{KKLNR23,SRP23}. Each of these symmetries, together with a parameter interpolating between the symmetric and the generic case, defines its own version of the $M$-cube. As for detailed balance with respect to an arbitrary full-rank state, a quantitative measure of the degree of violation of a given symmetry for an individual generator is, however, an open problem.

For example, a Kolmogorov operator satisfying detailed balance with respect to $\pi$ obeys $R_+\cK^TR_+^{-1}=\cK$ with $R_+={\rm diag}(\pi_1,\dots,\pi_N)$, which is one of the symmetries in the classification of Kolmogorov operators~\cite{SRPB25}. A general, nondiagonal $R_+$ can be viewed as a nondiagonal, or coarse-grained, detailed balance~\cite{SRPB25}. In the quantum case, the condition \eqref{eq:DBsigma} is a relation of the same type between $\cL^{*}$ and its adjoint, that is, a pseudo-Hermiticity with a positive metric determined by $\sigma$. This places detailed balance with respect to some full-rank state on the same footing as the symmetries considered in Refs.~\cite{KKLNR23,SRP23}.

The classical face, however, imposes strong restrictions. The requirement that the rates be real and non-negative imposes additional constraints, so that only some of the symmetry classes allowed by the general classification can be realized. Ref.~\cite{SRPB25} finds at most fifteen  classes for classical Markov generators, of which five are realized by analytic families, six by numerical sampling, while the existence of the remaining four is an open problem. A symmetry of a Lindblad operator thus may not survive superdecoherence, and a symmetry class of Kolmogorov operators need not have a quantum preimage within a given class of Lindblad operators. Connecting the symmetry classes of the quantum and the classical faces of the $M$-cube is therefore a challenging problem, which could raise many new questions.

Since the seminal idea of Bronstein was put forward almost a century ago, several generalizations of his cube have been proposed. In particular, the original cube was embedded in higher dimensions. As a fourth axis one can take a variable describing the quantum gravity degrees of freedom, which leads to the Bronstein hypercube of quantum gravity~\cite{Or18}, or Milgrom's acceleration~\cite{ESM24}, which modifies Newtonian dynamics~\cite{Mi83}. Another option is to label an axis by the Boltzmann constant $k_B$ (incidentally introduced by Planck in the same paper in which his constant $h$ appeared). Setting it to zero turns off thermal fluctuations, and statistical mechanics reduces to a deterministic theory.

The $M$-cube can be extended in the same spirit. All ensembles considered so far are purely dissipative, $H=0$. %
A generic Lindblad operator also contains a Hamiltonian part,
\begin{equation}
\cL_\alpha(\rho)=-i\alpha[H,\rho]+\cL_D(\rho),
\label{eq:Lalpha}
\end{equation}
where $\cL_D$ is the dissipative part studied above and $\alpha\geq 0$ weighs the Hamiltonian against the dissipation. Spectra of such random Lindblad operators were analyzed in Ref.~\cite{HTDZ26}. There $H$ is drawn from the Gaussian unitary ensemble and normalized so that both parts of $\cL_\alpha$ have spectral widths of the same order, $1/N$, which makes $\alpha$ a meaningful relative weight. For $\alpha=0$ one recovers the lemon-shaped support of Ref.~\cite{Lemon19}. As $\alpha$ grows, the support is stretched along the imaginary axis and narrowed along the real axis. It is noteworthy that, at $\alpha=1/2$, the support becomes a disk of radius $\sqrt{1+\sqrt{2}}$ in the rescaled variable $N(\ell+1)$~\cite{HTDZ26}.

\begin{figure}[t]
\centering
\includegraphics[width=\columnwidth]{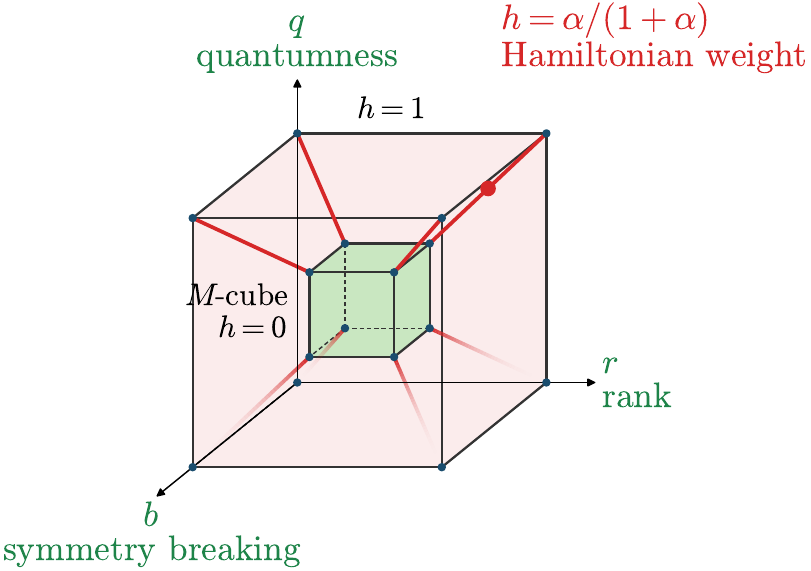}
\caption{\textbf{$M$-tesseract.} The $M$-cube of purely dissipative Lindblad operators (inner cube, $h=0$) is extended by the fourth axis $h=\alpha/(1+\alpha)$, where $\alpha$ is the relative weight of the Hamiltonian part of the Lindblad operator, Eq.~\eqref{eq:Lalpha}. The outer cube, $h=1$ ($\alpha\to\infty$), corresponds to Lindblad operators dominated by a random Hamiltonian. Red lines join the corresponding vertices of the two cubes. The lines leading to the classical face $q=0$ of the outer cube fade away, since superdecoherence, Eq.~\eqref{eq:Kq}, destroys the Hamiltonian part.}
\label{fig:tesseract}
\end{figure}

Unlike the parameters $b$, $r$ and $q$, the weight $\alpha$ is not restricted to the unit interval and can be arbitrarily large. Mapped onto the unit interval, for example by $h=\alpha/(1+\alpha)$, it can serve as a fourth axis, with $h\to1$ for $\alpha\to\infty$. The $M$-cube then becomes the face $h=0$ of an $M$-tesseract with coordinates $(r,b,q,h)$, sketched in Fig.~\ref{fig:tesseract}. The vertex $(1,1,1,1)$ hosts Lindblad operators dominated by a random Hamiltonian, and the edge joining it to the vertex $(1,1,1,0)$ is the interpolation studied in Ref.~\cite{HTDZ26}. The $M$-tesseract is, however, weak in one respect. Namely, the Hamiltonian part does not survive superdecoherence, Eq.~\eqref{eq:Kq}, as discussed in Ref.~\cite{Lemon21}, so at $q=0$ the parameter $h$ has no effect on the resulting Kolmogorov operator, and the face $q=0$ of the $M$-tesseract consists of identical copies of the classical face $(r,b,0)$ of the $M$-cube. %
The presence of a Hamiltonian thus affects only the quantum part of the $M$-tesseract and fades away as $q$ decreases.

\section{Outlook}
\label{outlook}

We introduced a Bronstein-like cube of Markov generators. 
The three axes  $(r,b,q)$ represent, respectively, the rescaled Kossakowski rank $r$ of the generator, the breaking of the detailed balance condition \cite{Alicki-DB,Gorini-DB2}, 
and the  quantumness parameter 
$q \in [0,1]$.
Typical Lindblad operators occupy  the   $(1,1,1)$  vertex of the cube.
By decreasing the parameter  $q$ to  $0$, we induce the transition from the quantum to the classical face of the cube. During this transition,
the universal lemon-like shape of the spectrum of typical Lindblad operators~\cite{Lemon19} changes into the spindle-like shape characteristic of
random Kolmogorov operators~\cite{Timm1,Lemon21}.

Furthermore, the idea of a unifying cube, which we applied to Markov generators, can also be applied to other structures 
relevant for quantum theory. As any trace-preserving quantum operation $\Psi$
determines a Lindblad operator, ${\cal L}_{\Psi}:= \Psi-\oper$,
it is natural to introduce a variant of the cube
for quantum maps. In this construction, presented in Section~\ref{MapCube},
the parameter $b$ labels the symmetry-breaking axis,
so the case $b=0$ implies the flip symmetry (\ref{psi_SWAP}).
In a similar manner,
the cube idea can be used to arrange quantum states, as we show in Section~\ref{App:stateCube}. 

\begin{widebottomfigure}
\centering
\includegraphics[width=\textwidth]{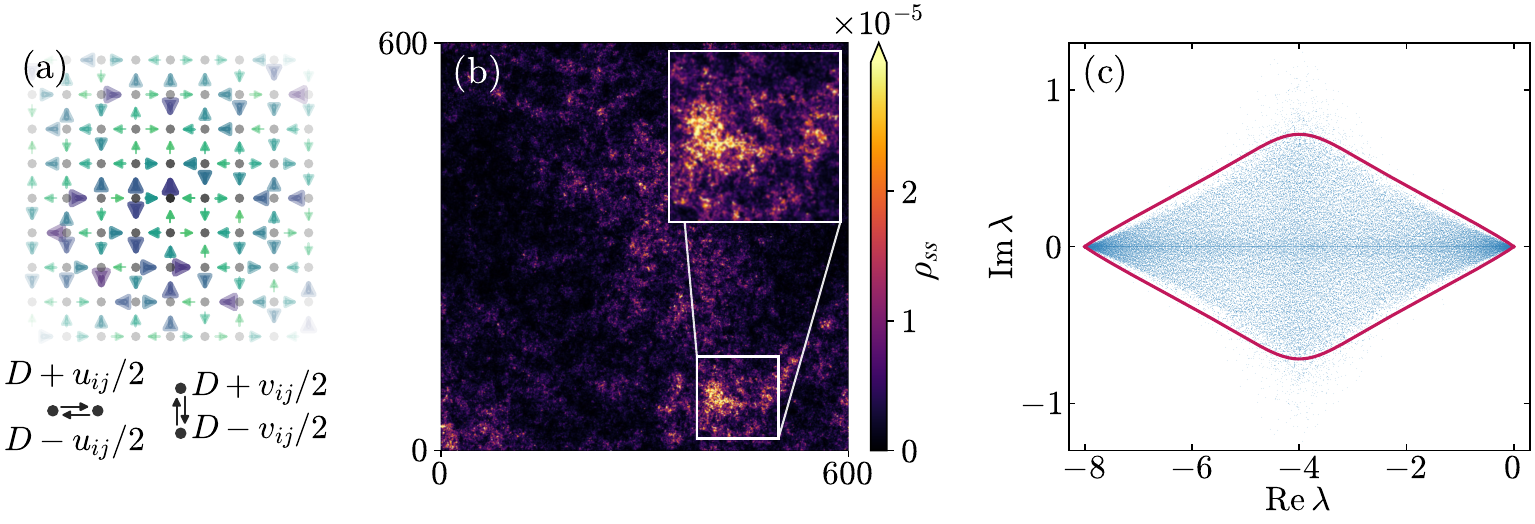}
\caption{\textbf{Chalker--Wang model of diffusion in a random velocity field~\cite{ChW97}.} (a) Fragment of the square lattice with periodic boundary conditions. The arrows show the direction of the random velocities, $u_{ij}$ on the horizontal links and $v_{ij}$ on the vertical links, and their thickness and color encode the magnitude of the velocity. The rate along a link is $D+u_{ij}/2$ [$D+v_{ij}/2$] in the direction of the arrow and $D-u_{ij}/2$ [$D-v_{ij}/2$] against it. (b) Asymptotic state $p_{ss}$, that is, the diagonal of $\rho_{ss}$, on a periodic $600\times600$ lattice. The inset magnifies the $120\times120$ region. (c) Spectra of the Kolmogorov operators, Eq.~\eqref{eq:ChalkerWang}, for six realizations on a periodic $100\times100$ lattice (dots). The solid line is the boundary of the spectrum obtained with the self-consistent Born approximation (see 
Appendix~\ref{App:ChalkerWang}). 
$D=1$, and the velocities are drawn from a Gaussian distribution of unit variance truncated at $|u_{ij}|,|v_{ij}| =   
2D$.}
\label{fig:chalker}
\end{widebottomfigure}

From the physical perspective, the face $r=0$ of the $M$-cube and its vicinity are the most interesting. Dissipation in physical models is restricted by locality and by the topology of interactions. In addition, for a system of $n$ interacting quantum bodies, the number of jump operators typically grows linearly (or even remains constant) with $n$, while the dimension $N$ of the Hilbert space grows exponentially. The relative rank $r$ of the corresponding Lindblad operators therefore vanishes exponentially with the system size. 

Random Lindblad operators with local jump operators were studied by Wang, Piazza and Luitz~\cite{Luitz2020}, who showed that locality organizes the spectrum into well separated clusters and leads to a hierarchy of relaxation timescales. On the classical face, the analogous ensembles are represented by sparse random Kolmogorov operators, in which the number of non-zero rates grows linearly or polynomially with the dimension. Sparsity of Kolmogorov operators closes the spectral gap, and the shape of the spectral edges is determined by the tails of the rate distribution~\cite{Nakerst2023}. 

This makes the vicinity of the face $r=0$ qualitatively different from the rest of the cube. For dense random generators all eigenvalues, except the stationary one, concentrate in a region of size $N^{-1/2}$ (or smaller) around $-1$, see Eq.~\eqref{eq:Kolmogorov_dense}. All non-stationary modes then decay at nearly the same rate, the spectral gap stays of order one as $N$ grows, and the relaxation to the stationary state is exponential. Near the face $r=0$ this picture breaks down. The support of the spectrum no longer shrinks with increasing $N$, the spectral gap closes, and the eigenvalues accumulate near the stationary eigenvalue, which is equal to zero. The relaxation is then governed by a continuum of slow modes rather than by a single rate. It is no longer exponential, and the relaxation time grows with the size of the system. %

\widebottomspace

The model of diffusion in a random velocity field introduced by Chalker and Wang~\cite{ChW97,Free4} is a good illustration. In this model a classical particle hops between the nearest neighbors of a two-dimensional square lattice of $N$ sites with periodic boundary conditions. The horizontal link leaving site $(i,j)$ carries a random velocity $u_{ij}$ and the vertical one a random velocity $v_{ij}$, both drawn from a Gaussian distribution truncated at $|u_{ij}|,|v_{ij}| = 2D$, where $D$ is the diffusion constant. The hopping rate along a horizontal link is $D+u_{ij}/2$ in the direction of the velocity and $D-u_{ij}/2$ in the opposite direction, and analogously with $v_{ij}$ for a vertical link, see Fig.~\ref{fig:chalker}(a). The probability $p_{ij}$ to find the particle at site $(i,j)$ then evolves according to
\begin{equation}
\begin{aligned}
\dot p_{ij}={}&\Big(D-\frac{u_{ij}}{2}\Big)p_{i+1,j}+\Big(D+\frac{u_{i-1,j}}{2}\Big)p_{i-1,j}\\
&+\Big(D-\frac{v_{ij}}{2}\Big)p_{i,j+1}+\Big(D+\frac{v_{i,j-1}}{2}\Big)p_{i,j-1}\\
&-\Big[4D+\frac{u_{ij}-u_{i-1,j}+v_{ij}-v_{i,j-1}}{2}\Big]p_{ij}.
\end{aligned}
\label{eq:ChalkerWang}
\end{equation}
The Kolmogorov operator $\cK$ defined by Eq.~\eqref{eq:ChalkerWang} is a discretized Fokker--Planck operator with a random drift. The forward and backward rates on a link differ, and the velocity field is generically not a gradient, so the products of rates around a closed plaquette do not coincide in the two directions. Kolmogorov's criterion is then violated, and $\cK$ breaks detailed balance. The Chalker--Wang model thus lives on the classical face $q=0$ of the $M$-cube, close to the edge $r=0$, at a value $b>0$ set by the strength of disorder. 

The Kolmogorov generator of the model is indeed very sparse. Each column of $\cK_{CW}$ contains only four non-zero rates, those to the nearest neighbors, out of $N-1$ possible ones. The number of non-zero off-diagonal entries is therefore $4N$, and the relative rank vanishes as $1/N$. The model is a lattice realization of the sparse rank-preserving ensembles of Section~\ref{sec:mask}, with a symmetric mask fixed by the nearest-neighbor structure of the lattice. As discussed for $b>0$, sparsity combined with strongly fluctuating rates leads to a localization of the asymptotic state $p_{ss}$, see Section~\ref{sec:alongTransition}. Here the localization acquires a two-dimensional structure, see Fig.~\ref{fig:chalker}(b), and $p_{ss}$ concentrates on clusters and filaments specific to the random velocity field.  For a lattice of $600\times600$ sites, the entries of the steady-state probability vector  span almost three orders of magnitude and form a fine web-like structure of bright clusters.

The spectrum of $\cK_{CW}$ fills a lens-shaped region of the complex plane between the stationary eigenvalue $\lambda=0$ and $\lambda=-8D$, see Fig.~\ref{fig:chalker}(c). The spectral boundary of $\cK_{CW}$ was estimated by Chalker and Wang by using the self-consistent Born approximation~\cite{Free4}. In the limit of an infinite lattice, it can be expressed in closed form through a complete elliptic integral, see Fig.~\ref{fig:chalker}(c) (see also  Appendix~\ref{App:ChalkerWang} for the contour derivation). %
The spectral support therefore does not shrink with $N$, in contrast to the dense ensembles. 

Sparsity alone does not specify the spectral properties of an ensemble, and the pattern of non-zero elements, encoded in the mask $M$, %
matters as well. One example is provided by the dissipative Sachdev--Ye--Kitaev (SYK) Lindblad operators, in which jump operators are few-body products of Majorana fermions, and the jump operators are therefore very sparse in the Fock basis~\cite{SRP22,KNR22}. The sparsity of the jump operators has a strong effect on the spectrum of SYK Lindblad operators in the thermodynamic limit~\cite{SYKLindbladians}. %

Finally, detailed balance is sometimes violated on purpose. Non-reversible Markov chains were proposed as samplers of a prescribed stationary distribution that perform faster than reversible chains~\cite{DiaconisHolmesNeal2000,TuritsynChertkovVucelja2011}. For example, the lifted totally asymmetric simple exclusion process (TASEP) samples the same distribution as the reversible Metropolis algorithm, but with polynomial speedups of both the relaxation and the mixing times~\cite{EK24}. %
The lifted TASEP serves as an example of a structured non-reversible generator whose spectrum, in contrast to that of typical random generators, does not shrink as an inverse power of the dimension. Such generators combine a fixed stationary state with a maximal, but highly structured, violation of detailed balance. They thus live on the classical face at $b>0$, within the fibration (see Section~\ref{Generalizations}), far from the typical ensembles.

\begin{acknowledgments}
K{\.Z} acknowledges funding by the European Union under ERC
Advanced Grant TAtypic, Project No. 101142236. SD acknowledges support from the Norwegian Research Council through the Norwegian Quantum Software Center (NorQSoft, project number 361350). DC was supported by the Polish National Science Centre project No. 2024/55/B/ST2/01781. 
 This work also benefited from discussions and meetings (DC and SD) within the activities of COST Action CA24109, \textit{Many-body Open Quantum Systems (QOpen)}, supported by COST: European Cooperation in Science and Technology.

\end{acknowledgments}

\appendix

\section{Justification of the RMT models}
  \label{App:RMT}

Having generated a sparsity mask $M$, the jump operators are given by $(L_{\alpha})_{ij} = M_{ij}X^{\alpha}_{ij}$. Assuming that the normalization of the Kossakowski matrix, $\tr K = N$, is relaxed to hold on average, $N = \<\tr K\> = \<\sum_{\alpha=1}^{R_{\cL}}\tr L_{\alpha}L_{\alpha}^{\dagger}\>$, the elements $X_{ij}^{\alpha}$ are independent identically distributed Gaussians with variance $\<|X_{ij}|^2\> = N/R_{\cL}^2 =:\sigma^2$ and correlations between elements on the opposite sides of the diagonal $\<X_{ij}X_{ji}\> =(1-b) \sigma^2$. 

The first term in the vectorized Lindbladian can be written as \nb{$\Phihat = (M\otimes M) \odot Y$}, where
\begin{equation}
    Y = \sum_{\alpha=1}^{R_{\cL}} X^{\alpha}\otimes \overline{X}{}^{\alpha}.
\end{equation}
Therefore, $\Phihat$ itself is sparse with the new sparsity mask given by $M\otimes M$. The matrix $X^{\alpha}$  is drawn from the elliptic ensemble with ellipticity $\tau=(1-b)$. The ellipticity parameter of $Y_{\alpha} = X^{\alpha}\otimes \overline{X}{}^{\alpha}$ is therefore $\tau_{Y} = \<\tr Y_{\alpha}^2\> / \< \tr Y_{\alpha}Y_{\alpha}^{\dagger}\> = (1-b)^2=\tau^2$. 
Since the matrix $Y$ is a sum of a large number of $Y_{\alpha}$, which are independent, by the free central limit theorem, the spectrum of its random part converges to the ellipse with semiaxes \nb{$N\sqrt{R_{\cL}}\,\sigma^2(1\pm\tau^2)=N^2R_{\cL}^{-3/2}(1\pm\tau^2)$}.
Another component of $\Phihat$  originates from the fact that some elements of $Y$ have non-zero mean. More specifically, \nb{$\<Y_{ii,jj}\> = \sum_{\alpha=1}^{R_{\cL}}\<X_{ij}^{\alpha}\overline{X}{}^{\alpha}_{ij}\> = R_{\cL}\sigma^2=N/R_{\cL}$}. This component is independent of the randomness in $X$, the only randomness is given by the (random) mask $M$, hence we denote this component as $\Phihat^{M}$.

The random component $Y^R$ can be modeled as an elliptic matrix rescaled by a factor of $N^2/R_{\cL}^{3/2}$ with the ellipticity parameter of 
$\tau^2 = (1-b)^2$. The sparsity mask leaves a fraction of $R_{\cL}^2/N^4$ elements non-zero, effectively shrinking the spectrum by a factor of $R_{\cL}/N^2$. Therefore, the spectrum of the random part $\Phihat^{R}$ is on the scale $R_{\cL}^{-1/2}$. The non-zero elements in the deterministic component are given as $\Phihat^{M}_{ii,jj} = \frac{N}{R_{\cL}}M_{ij}$ and its non-zero block is the $N\times N$ matrix $\frac{N}{R_{\cL}}M$. Apart from the leading eigenvalue close to $1$, the spectrum of this block is on the scale of $\sqrt{N/R_{\cL}-1/N}$, the same as for the mask term in the model~\eqref{eq:Kolmogorov_model} of the Kolmogorov operator. This is larger than the scale of the random part by a factor of order $\sqrt{N}$, but concerns only $N$ of the $N^2$ eigenvalues. Due to the symmetry of the mask, $\Phihat^{M}$ is also symmetric. We remark that the sparsity pattern of the deterministic component can be written as $(M\otimes M)\odot (\oper_{N}\otimes \oper_{N})^{\sharp}$, where $^{\sharp}$ denotes the reshuffling operator.

The second component of the Lindbladian can be written as
\begin{equation}
\begin{aligned}
    \Phidag(\oper)_{ik} &= \sum_{j=1}^{N} M_{ij}M_{jk}  \varphi^{(j)}_{ik}, \\
    \varphi^{(j)}_{ik} &= \sum_{\alpha=1}^{R_{\cL}} \overline{X}{}^{\alpha}_{ji} X^{\alpha}_{jk}.
\end{aligned}
\end{equation}
Diagonal and off-diagonal elements require separate treatment as for $i=k$ the product of two masks simplifies since $(M_{ij})^2 = M_{ij}$, while for $i\neq k$ the two elements of the masks can be treated as independent. The different nature of these components, which we denote $\Phidag_{\rm diag}$ and $\Phidag_{\rm off}$, leads to their different scales at large $N$ and $R_{\cL}$.

Starting first with the diagonal part, we observe that $\varphi_{ii}^{(j)}$ is a sum of squared moduli of complex Gaussians. Therefore, it is a random variable with the distribution of 
$\frac{1}{2}\sigma^2 \chi^2_{2R_{\cL}}$, where $\chi^2_{k}$ is the chi-squared distribution with $k$ degrees of freedom. At large $R_{\cL}$ this distribution can be approximated by a Gaussian with mean $N/R_{\cL}$ and variance $N^2/R_{\cL}^3$. The elements of  $\Phidag_{\rm diag}$ are then sums of  $k$ such independent random variables. The number of summands is given by the number of non-zero elements in the $i$-th column of the mask. This number is a random variable, which we model by the binomial distribution with the parameter $p=R_{\cL}/N^2$, treating the non-zero elements in $M$ as independent up to symmetry. This way we arrive at \eqref{eq:DiagonalBinomial}.

Off-diagonal elements of $\varphi^{(j)}$ are given by the sum of independent complex random variables of zero mean. At large $R_{\cL}$, by the central limit theorem, this sum converges to the Gaussian distribution of zero mean and variance $\<|\varphi^{(j)}_{ik}|^2\>=\sigma^4 R_{\cL}$. Therefore, $\varphi^{(j)}$ can be modeled by a GUE matrix rescaled by a factor $(N/R_{\cL})^{3/2}$. Elements of $\Phidag_{\rm off}$ are then obtained as a sum of independent copies $\varphi^{(j)}$, where the number of terms is determined by the number  of cases when both $M_{ij}=1=M_{jk}$. This number, in turn, is encoded in the $ik$-th element of the matrix $M^2$ and determines the rescaling factor of the variance as compared to a single Gaussian. Therefore, the entry-wise square root in the final model \eqref{eq:OffdiagModel} is needed.

The presence of the mask matrix introduces a non-trivial change in the spectrum, in terms of the shape of the density, but also on its scale. To estimate the latter, we calculate the variance of eigenvalues of $\Phidag_{\rm off}$.  Since this matrix is traceless, the variance is given by the second spectral moment
\begin{equation}
\begin{aligned}
   \< \frac{1}{N} \tr\, (\Phidag_{\rm off})^2 \>
   ={}& \frac{1}{N}
   \sum_{\substack{i,k=1 \\ i\neq k}}^{N} \sum_{j,l=1}^{N} \sum_{\alpha,\beta=1}^{R_{\cL}}
   \big\langle M_{ij}M_{jk}M_{kl}M_{li}\\
   &\times \overline{X}{}^{\alpha}_{ji} X^{\alpha}_{jk}\overline{X}{}^{\beta}_{lk}X^{\beta}_{li}\big\rangle
\end{aligned}\nonumber
\end{equation}
Here the average $\<\ldots\>$ is taken with respect to the Gaussian randomness in $X$ and the randomness in the mask matrix. Gaussian expectations are evaluated with the use of
$
    \< X_{ij}^{\alpha}\overline{X}{}^{\beta}_{kl}\> = \sigma^2 \delta_{\alpha\beta}\delta_{ik}\delta_{jl}
$, leading to
\begin{equation}
    \< \frac{1}{N} \tr\, (\Phidag_{\rm off})^2 \> =\frac{N}{R_{\cL}^3} \sum_{\substack{i,k=1 \\ i\neq k}}^{N} \sum_{j=1}^{N} \<M_{ij}M_{jk}\>.
\end{equation}
Since $i\neq k$, the two terms can be treated as independent, the expectation factorizes and we can use $\<M_{ij}\> = R_{\cL}/N^2$, which is the \nb{fraction} of non-zero elements in $M$. This finally yields
\begin{eqnarray}
    \< \frac{1}{N} \tr\, (\Phidag_{\rm off})^2 \> = \frac{1}{R_{\cL}} - \frac{1}{R_{\cL}N}.
\end{eqnarray}
The second term can be neglected and we conclude 
that the spectrum of $\Phidag_{\rm off}$ is on the scale $R_{\cL}^{-1/2}$.

\section{Pastur equation with elliptic matrices}
\label{App:Pastur}

In this appendix we derive equations for the borderline of the spectra of RMT models for the Lindbladian \nb{at full rank, Eqs.~(\ref{eq:borderline11})--(\ref{eq:GLemon}), and for the Kolmogorov operator, Eqs.~(\ref{eq:borderline1})--(\ref{eq:GKolmog})}. In both cases the RMT model is of the form $A+B$, where $A$ is a matrix from the real elliptic ensemble and $B$ is a Hermitian matrix.

The derivation is similar to the maximally asymmetric case presented in~\cite{Lemon19,Lemon21} and utilizes the framework of non-Hermitian free probability, see~\cite{Free1,Free2,Free3,Free4,Free5} for details. We start with the non-Hermitian Pastur equation
\begin{equation}
\cG_B\bigl( Q - \cR_A(\cG(Q))\bigr) = \cG(Q).
\label{eq:PasturNH}
\end{equation}
Here, $\cR_A$ is the quaternion $R$-transform for the elliptic ensemble with the ellipticity parameter $\tau^2=(1-b)^2$, which reads
\begin{equation}
\cR_A(\cG) = \left(\begin{array}{cc}
\tau^2 \cG_{11} & \cG_{12} \\
\cG_{21} & \tau^2 \cG_{22}
\end{array}\right)
\end{equation}
The quaternion Green's function of a Hermitian matrix $B$ is given by $\cG_B(Q) = \gamma \oper_2 - \gamma'Q^{\dagger}$ with
\begin{equation}
\gamma = \frac{uG(u) - \overline{u} G(\overline{u})}{u-\overline{u}},\qquad \gamma'= \frac{G(u)-G(\overline{u})}{u-\overline{u}},
\end{equation}
where $u$ and $\overline{u}$ are the eigenvalues of a quaternion matrix
and $G(z)$ is the complex Green's function  of a Hermitian matrix $B$.
With that, \eqref{eq:PasturNH} is transformed into
\begin{equation}
\begin{aligned}
\left(\begin{array}{cc}
\gamma & 0 \\
0 & \gamma
\end{array}\right) &- \gamma'
\left( \begin{array}{cc}
\zb - \tau^2 \overline{\cG}_{11} & - \overline{\cG}_{21} 
\\
-\overline{\cG}_{12} & z-\tau^2 \overline{\cG}_{22}
\end{array}\right)\\
&=
\left(\begin{array}{cc}
\cG_{11} & \cG_{12} \\
\cG_{21} & \cG_{22}
\end{array}\right),
\end{aligned}
\end{equation}
where we already set $w=0$ in the quaternion $Q$.
Taking into account that $\cG_{12} = - \overline{\cG}_{21}$, the equation for the upper-right component reads
$
(\gamma'+1)\cG_{12} =0.
$
The trivial solution $\cG_{12}=0$ is valid outside of the spectrum, while inside we have $\gamma'=-1$. 

At the border of the spectrum the Green's function is continuous and these solutions match. 
The equation for the upper-left component reads
\begin{equation}
\gamma - \gamma'(\zb - \tau^2 \overline{\cG}_{11}) = \cG_{11} \label{eq:11}
\end{equation}

At the border and inside the spectrum we can set $\gamma'=-1$. Additionally, at the border of the spectrum $\cG_{12}=\cG_{21}=0$, therefore the eigenvalues of $Q - \cR_A(\cG(Q))$ in the Pastur equation~\eqref{eq:PasturNH} are
\begin{align}
u = z - \tau^2 \cG_{11}, 
\\
\overline{u} = \zb - \tau^2 \overline{\cG}_{11}.
\end{align}
Note that \eqref{eq:11} at the border of the spectrum can be rewritten as
\begin{equation}
\gamma + u = \frac{\zb - \overline{u}}{\tau^2}.
\end{equation}
Therefore, the following set of two equations determines the borderline of the spectrum:
\begin{align}
G(u) - G(\overline{u} ) + u-\overline{u} &=0 %
\\
\tau^2 \frac{u G(u) - \overline{u} G(\overline{u})}{u-\overline{u}} + \tau^2\overline{u} &= z-u %
\end{align}

\section{Spectral boundary of the Chalker--Wang model}
\label{App:ChalkerWang}

In this appendix we derive the closed form of the boundary of the spectrum of the Chalker--Wang generator
\cite{ChW97,Free4}, written in
Eq.~\eqref{eq:ChalkerWang}, and shown in Fig.~\ref{fig:chalker}(c). Without disorder the generator is diagonal in momentum space, with eigenvalues $-\epsilon(\mathbf{q})$, where
\begin{equation}
\epsilon(\mathbf{q})=2D\,(2-\cos q_x-\cos q_y)
\end{equation}
and $q_{x,y}=2\pi m_{x,y}/L$, $m_{x,y}=0,\dots,L-1$, on a periodic $L\times L$ lattice with $N=L^2$ sites. The velocities $u_{ij}$ and $v_{ij}$ are independent, with zero mean and variance $\sigma^2=\langle u_{ij}^2\rangle=\langle v_{ij}^2\rangle$. In the self-consistent Born approximation the eigenvalues $\lambda=x+iy$ fill the region of the complex plane bounded by the curve~\cite{Free4}
\begin{equation}
\frac{\sigma^2}{N}\sum_{\mathbf{q}}\frac{(1+\cos q_x)(2-\cos q_x-\cos q_y)}{\left[x+\epsilon(\mathbf{q})\right]^2+y^2}=1.
\label{eq:CWsum}
\end{equation}
The sum can be evaluated in closed form in the limit $L\to\infty$. We introduce
\begin{equation}
a=2+\frac{\lambda}{2D},\qquad s=\cos q_x+\cos q_y,
\end{equation}
so that the denominator in Eq.~\eqref{eq:CWsum} equals $4D^2|a-s|^2$. The denominator is invariant under the exchange $q_x\leftrightarrow q_y$. Symmetrizing the numerator with respect to this exchange replaces it by $w(s)=(4-s^2)/2$. For $L\to\infty$ the sum becomes the average $\langle\dots\rangle_{\mathbf{q}}$ over the Brillouin zone, and Eq.~\eqref{eq:CWsum} takes the form
\begin{equation}
\frac{\sigma^2}{4D^2}\left\langle\frac{w(s)}{|a-s|^2}\right\rangle_{\mathbf{q}}=1.
\label{eq:CWinf}
\end{equation}
Since $\mathrm{Im}\,(a-s)^{-1}=-\mathrm{Im}\,a/|a-s|^2$ and $\mathrm{Im}\,a=y/2D$, the average in Eq.~\eqref{eq:CWinf} equals $-(2D/y)\,\mathrm{Im}\,h(a)$, where
\begin{equation}
h(a)=\left\langle\frac{w(s)}{a-s}\right\rangle_{\mathbf{q}}=\frac{a+(4-a^2)\,g(a)}{2}.
\end{equation}
The second equality follows from the identity $(4-s^2)/(a-s)=(4-a^2)/(a-s)+a+s$ and $\langle s\rangle_{\mathbf{q}}=0$. Here
\begin{equation}
g(a)=\left\langle\frac{1}{a-s}\right\rangle_{\mathbf{q}}=\frac{2}{\pi a}\,\mathrm{K}\!\left(\frac{4}{a^2}\right)
\end{equation}
is the Green's function of the square lattice, $\mathrm{K}(m)=\int_0^{\pi/2}(1-m\sin^2\theta)^{-1/2}d\theta$ is the complete elliptic integral of the first kind with parameter $m$, and the branch is fixed by $g(a)\simeq1/a$ for $|a|\to\infty$. The boundary of the spectrum is therefore given by
\begin{equation}
-\frac{\sigma^2}{4Dy}\,\mathrm{Im}\left[a+\frac{2(4-a^2)}{\pi a}\,\mathrm{K}\!\left(\frac{4}{a^2}\right)\right]=1,
\label{eq:CWboundary}
\end{equation}
with $a=2+(x+iy)/2D$. For $y>0$ the left-hand side decreases monotonically in $y$, so for each $x$ in $(-8D,0)$ the upper branch $y_B(x)$ follows from a one-dimensional root search, and the lower branch is $-y_B(x)$. No diagonalization or two-dimensional quadrature is needed. Since $w(s)=w(-s)$, the curve is symmetric with respect to the reflection $x\to-8D-x$, and it closes at $\lambda=0$ and $\lambda=-8D$. For finite $L$, Eq.~\eqref{eq:CWsum} with the zero mode $\mathbf{q}=0$ omitted reproduces Eq.~\eqref{eq:CWboundary} to high accuracy already for moderate $L$.

The variance $\sigma^2$ in Eq.~\eqref{eq:CWboundary} is the variance of the actual distribution of velocities. For a Gaussian of unit variance truncated at $|u_{ij}|\leq 2D$ with $D=1$, it is $\sigma^2=1-4\varphi(2)/\mathrm{erf}(\sqrt{2})\approx0.774$, where $\varphi$ is the standard normal density. With this value, Eq.~\eqref{eq:CWboundary} encloses about $97.8\%$ of the eigenvalues of six realizations on a $100\times100$ lattice, see Fig.~\ref{fig:chalker}(c). The boundary is not a strict bound, since the self-consistent Born approximation neglects fluctuations, and some eigenvalues of finite lattices lie outside of it. The reflection symmetry of the boundary does not imply an exact pairing of eigenvalues in a single realization. One exact property is worth noting. For even $L$ the vector $\chi_{ij}=(-1)^{i+j}$ is an eigenvector of $\cK$ with eigenvalue $-8D$, because the sum of the incoming and outgoing rates at every site of Eq.~\eqref{eq:ChalkerWang} equals $8D$.

\section{Spectra of Markov generators near the edge $r=0$}
\label{App:lowrank}
Here we sketch the derivation of Eqs.~\eqref{eq:contour_lowrank} and~\eqref{eq:lemon_m}. In both cases the generator has the form $\mathcal{G}=\mathcal{J}-\Gamma$ of a gain (jump) term $\mathcal{J}$ minus a diagonal decay term $\Gamma$. For Lindbladians, Eq.~\eqref{Lind1}, the gain is $\mathcal{J}=\Phihat$ and the decay term is $\Gamma=\frac12\big(\Phidag(\oper)\otimes\oper+\oper\otimes\overline{\Phidag(\oper)}\big)$, i.e., the anticommutator part $\frac12\{\Phidag(\oper),\cdot\}$; in the eigenbasis of $\Phidag(\oper)$, with eigenvalues $x_i$, it is diagonal with the decay rates $\frac12(x_i+x_j)$ of the coherences $|i\rangle\langle j|$. For Kolmogorov operators the gain is the off-diagonal part of $\cK$, the rates $S_{ij}$, and the decay term is the diagonal, $\Gamma={\rm diag}(-\cK_{jj})$, i.e., the escape rates $-\cK_{jj}=\sum_iS_{ij}$. Writing $z-\mathcal{G}=(1-T)(z+\Gamma)$ with $T=\mathcal{J}(z+\Gamma)^{-1}$, the boundary of the bulk is the curve on which the mean power of $T$ equals one. This turns the boundary into an average over the law of the decay rates weighted by the strength of the gain feeding the corresponding state, which we call the \textit{size-biased} law of the decay rates.

\textit{Lindblad operators of fixed low rank.} For $R_{\cL}$ Ginibre jump operators the eigenvalues $x_i$ of $\Phidag(\oper)$ follow the Marchenko--Pastur law with mean $1$ and variance $1/R_{\cL}$. The gain $\Phihat$ couples the coherences $|i\rangle\langle j|$ with weight $\sqrt{x_ix_j}$. The boundary therefore reads $R_{\cL}^{-1}\,\mathbb{E}\big[xy/|\ell+\frac12(x+y)|^2\big]=1$, with $x,y$ independent Marchenko--Pastur variables. The key fact is that the size-biased Marchenko--Pastur law, $x\,\mu(dx)$, is a semicircle centered at $1+1/R_{\cL}$ with variance $1/R_{\cL}$, for every $R_{\cL}$. After the substitution $w=\sqrt{R_{\cL}}\,(\ell+1+1/R_{\cL})$ the boundary becomes that of the full-rank lemon, Eq.~\eqref{eq:borderline22} at $b=1$, which gives Eq.~\eqref{eq:lemon_m}. The shape is exact; only the scale and the shift depend on $R_{\cL}$. The density inside is not fixed by the boundary. For $R_{\cL}=1$ the Marchenko--Pastur law has a hard edge at $0$, so many coherences have small decay rates $\frac12(x_i+x_j)$, and the eigenvalues pile up at the tip $\ell=0$. For $R_{\cL}>1$ both edges are soft, and the density becomes more symmetric with growing $R_{\cL}$, approaching that of the vertex $(1,1,1)$~\cite{Lemon21}.

\textit{Kolmogorov operators of low  rank.} We write $\cK=Q\,{\rm diag}(-\cK_{jj})+{\rm diag}(\cK_{jj})$, with the column-stochastic matrix $Q_{ij}=S_{ij}/|\cK_{jj}|$. For the ensemble~\eqref{eq:classical_generic} with $R_{\cK}/N=O(1)$, the number of rates in a column is Poisson distributed with mean $R_{\cK}/N$, and the rates are exponential with mean $N/R_{\cK}$. The random graph is locally tree-like, and the cavity argument gives the boundary $\mathbb{E}_{\rm col}\big[\sum_iS_{ij}^2/|\lambda-\cK_{jj}|^2\big]=1$, which has the same structure as the boundary~\eqref{eq:CWsum} of the Chalker--Wang model. The mean square of a rate gives the prefactor $2N/R_{\cK}$. Weighting a column by the square of one of its rates adds an independent $\Gamma(3,N/R_{\cK})$ variable to its escape rate (the Mecke formula for Poisson patterns), which gives Eq.~\eqref{eq:contour_lowrank}. Since the escape rates are non-negative, the contour closes with a cusp at $\lambda=0$. As $R_{\cK}/N$ grows, while still $R_{\cK}/N\ll N$, the size-biased escape rate becomes Gaussian with the standard deviation $\sqrt{2N/R_{\cK}}$, and the contour converges to the spindle; its skewness decays only as $(R_{\cK}/N)^{-1/2}$, so the convergence is slow. In contrast to the rank-preserving ensembles of Section~\ref{sec:sparseRMT}, the rates fluctuate on the scale of their mean, which is why the bulk is complex. Numerically, for $N=1000$ and $R_{\cK}/N=2,\dots,16$, less than $1\%$ of the complex eigenvalues lie outside the contour. The cavity step is not proven here.

\medskip

\bibliography{cube_references}

\end{document}